\documentclass[11pt,a4paper]{article}
\usepackage[pagella]{preprint-style}
\usepackage[a4paper,margin=25mm]{geometry}
\usepackage{booktabs,array,longtable,graphicx,needspace}
\usepackage{titletoc}
\usepackage{xurl,hyperref}
\titlecontents{section}[0pt]{\addvspace{.8em}\bfseries}
  {Appendix \thecontentslabel\quad}{}{\titlerule*[.5pc]{.}\contentspage}
\titlecontents{subsection}[1.5em]{}
  {\thecontentslabel\quad}{}{\titlerule*[.5pc]{.}\contentspage}
\hypersetup{hypertexnames=false}

\AtBeginDocument{\setlength{\LTcapwidth}{\textwidth}}
\makeatletter\newcommand{\tablesize}[2]{\def\@currsize{\fontsize{#1}{#2}\selectfont}\@currsize}\makeatother
\newcommand{\checksec}[2]{\edef\srcnum{#1}\edef\texnum{#2}\ifx\srcnum\texnum\else\errmessage{Section number mismatch: #1 / #2}\fi}
\newcommand{\FixedNumber}{}
\theoremstyle{plain}
\newtheorem{fixedassumption}{Assumption}
\newtheorem{fixedlemma}{Lemma}
\newtheorem{fixedtheorem}{Theorem}
\newtheorem{fixedproposition}{Proposition}
\newtheorem{fixedcorollary}{Corollary}
\theoremstyle{definition}

\allowdisplaybreaks
\hypersetup{pdftitle={Complementarity in Program Take-Up: Marginal Treatment Effects in 2x2 Factorial Experiments with Noncompliance},pdfauthor={Kentaro Kawato}}
\begin{document}
\title{Complementarity in Program Take-Up: Marginal Treatment Effects in 2$\times$2 Factorial Experiments with Noncompliance\tnoteref{tn}}
\tnotetext[tn]{Date: December 29, 2026. I am grateful to Ryo Okui for his continued guidance and support. All errors are my own.}
\author{Kentaro Kawato\fnref{fa}}
\address{Graduate School of Economics, The University of Tokyo}
\fntext[fa]{\raggedright Graduate School of Economics, The University of Tokyo, 7-3-1 Hongo, Bunkyo-ku, Tokyo 113-0033, Japan.\\ Email address: \href{mailto:kawato-kentaro380@g.ecc.u-tokyo.ac.jp}{kawato-kentaro380@g.ecc.u-tokyo.ac.jp}}
\makeatletter\pps@maketitle\makeatother
\begin{abstract}
Policies are often carried out several at a time, and the relation between treatments then matters as well as the effect of each. We study $2\times2$ factorial experiments in which participants are randomly offered nothing, one of two treatments, or both, and may decline what they are offered. Whether the two treatments are complements or substitutes matters for at least two decisions that a policymaker may face after the experiment. The first is whether to withdraw a treatment, which can also change the use of the one that remains. The second is whether to subsidize one treatment, the other, or their joint use. We build on the framework of marginal treatment effects, which rests on a Roy model of choice, and add a complementarity term to the utility of using both treatments. Our main assumption is that this term is nonnegative for all participants or nonpositive for all participants. Take-up alone then reveals the sign of complementarity whenever offering one treatment changes the take-up of the other, and it determines or bounds the part of joint take-up that is due to complementarity and the share of participants who would stop using any treatment if fewer treatments were offered. With a parametric model of choice and separable mean outcomes, averages of marginal treatment effects give the effects of using both treatments on the participants who use both and the interaction effect. Marginal policy-relevant treatment effects from the same model compare the three subsidies. We apply these results to an experiment on psychiatric care and livelihoods assistance in India and an experiment on wage subsidies and training in Jordan.
\end{abstract}
\clearpage

\section{Introduction}\label{sec:1}\checksec{1}{\thesection}

Evaluating policies is a central task of empirical economics, and the policies that people face often come in combination. Evaluating each program on its own then leaves out an essential part of the problem. People who are offered two programs can use both, choose one of them, or decline both, and using one program may change how much they value the other. What a combined offer achieves therefore depends on how the two treatments relate to each other as well as on the effect of each.

\begin{figure}[htbp]
\centering
\renewcommand{\thefigure}{1}
\includegraphics[width=\linewidth,height=.68\textheight,keepaspectratio]{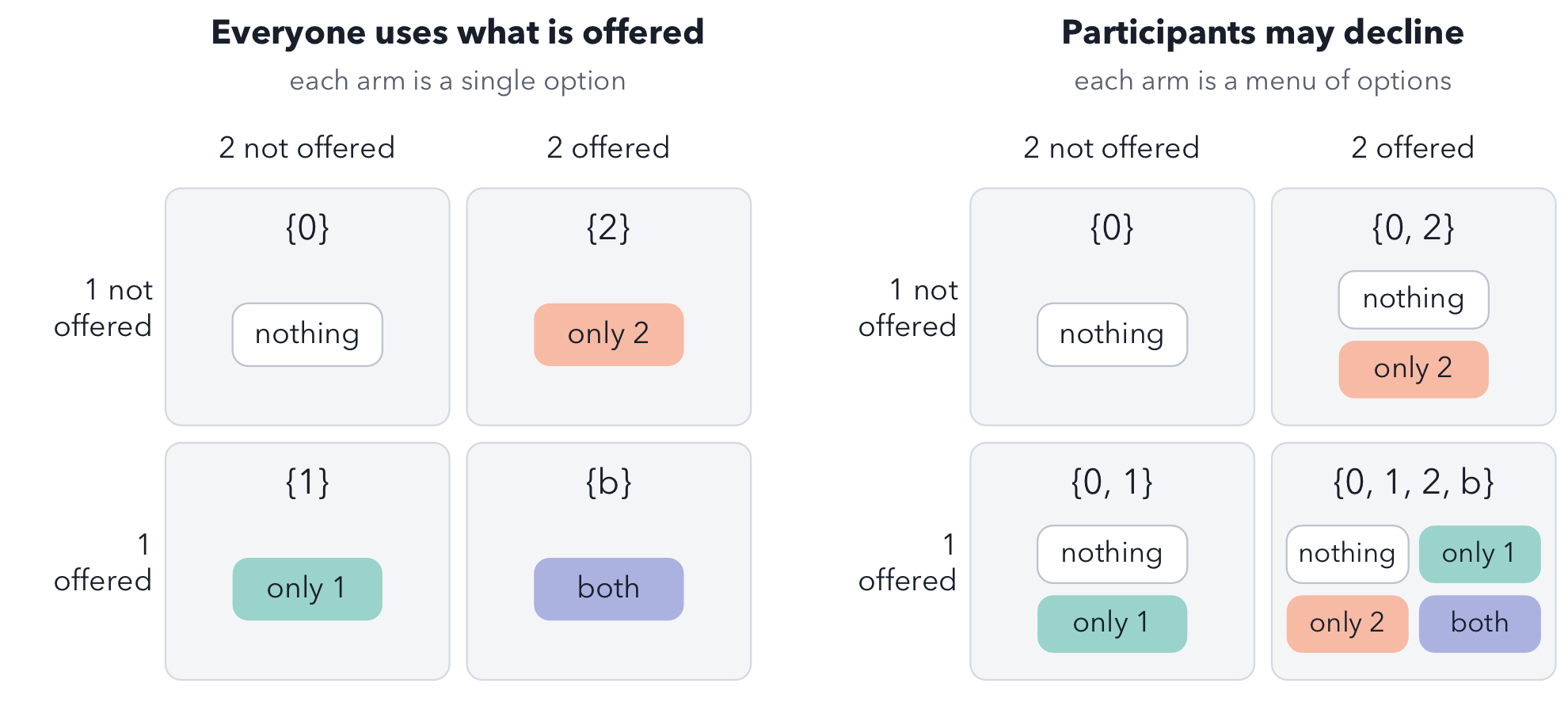}
\caption[]{\textbf{A $2\times2$ Experiment With and Without Full Compliance.} Note: Each cell is an arm of the experiment, with its menu at the top and the options in the menu below. Rows show whether treatment 1 is offered and columns whether treatment 2 is offered. Left: everyone uses what is offered, so each arm contains a single option. Right: participants may decline, so the menu of every arm includes using nothing.}\label{fig:1}
\end{figure}

This paper asks what a $2\times2$ factorial experiment reveals about that relation when participants may decline what they are offered. Each participant is randomly offered nothing, the first treatment, the second treatment, or both, and a participant who is offered both may use both, either one, or neither. The experiment is an encouragement design with two treatments, since it randomizes the offers and leaves use to the participants. Two such experiments serve as our examples. In India, Angelucci and Bennett (\citeyear{angelucci2024}) studied how to treat depression. They offered adults with symptoms of depression free psychiatric care and livelihoods assistance, which consisted of group meetings and individual help such as job placement or small loans. In Jordan, Groh et al.\ (\citeyear{groh2016}) studied how to help female community college graduates find work. They offered a voucher that paid an employer the equivalent of the minimum wage for up to six months if the employer hired the graduate, and a short course on communication, teamwork, and job search. Figure~\hyperref[fig:1]{1} compares this design with a $2\times2$ experiment with full compliance. With full compliance the arm determines what a participant uses. When she may decline, the arm determines the menu from which she chooses.

Experiments are often run to inform later policy, and for that purpose it matters whether the two treatments are complements or substitutes. They are complements if using one raises the value of using the other, and they are substitutes if it lowers that value. Estimates of the effect of each treatment do not show which is the case. Yet at least two decisions that a policymaker may face after the experiment depend on it.

The first decision is whether to stop offering a treatment. Suppose that one of the two treatments appears to have little effect on outcomes and the policymaker considers withdrawing it. The policymaker then needs to know how many people the program would lose. If the treatments are complements, some participants may use the remaining treatment only because the other is available, and they stop when it is withdrawn. If the treatments are substitutes, some participants may turn from the withdrawn treatment to the one that remains, and the use of that treatment rises. A treatment with little effect of its own can thus sustain the use of an effective one, which its estimated effect on outcomes would not show.

The second decision is how to encourage use. A policymaker who wants to improve outcomes can subsidize treatment 1, subsidize treatment 2, or subsidize using the two together. The policymaker then needs to know which of the three does the most for the people who respond to it. The three subsidies reach different people. A subsidy for one treatment also attracts participants who will use that treatment alone, whereas a subsidy for joint use attracts only participants who end up using both. If the policymaker expects the two treatments to work better together, a subsidy for joint use is an obvious candidate. Comparing it with the other two requires a framework in which a policy can act on the complementarity between the treatments.

To answer these questions, we build on the framework of Heckman and Vytlacil (\citeyear{heckman1999}, \citeyear{heckman2005}), in which marginal treatment effects rest on a Roy model of choice. We extend it to two treatments and add a complementarity term. Each arm of the experiment is a menu, and a participant chooses the option in her menu that gives her the highest utility. When only one treatment is offered, she uses it if its value to her exceeds her unobserved resistance to it. Using both treatments yields the sum of the two utilities plus a complementarity term, which is positive if the treatments are complements for her and negative if they are substitutes. The size of this term may differ across participants and may be related to their resistance and to their outcomes.

Our main assumption is that the complementarity term is nonnegative for all participants or nonpositive for all participants. The researcher need not know which. We can interpret this as an assumption that the nature of the treatments themselves determines the sign of complementarity, while its size may differ across participants. The assumption matters because the experiment shows only the net change in take-up. When a second treatment is offered, some participants may start using the first and others may stop, and a small net change can hide large movements in both directions. Under a common sign only one of these movements can occur, and the change in take-up counts the participants who make it. Section~\hyperref[sec:2]{2} uses this argument to learn who responds to the offers. We classify participants into nine response types according to what they would choose from each menu. Under a common sign, the take-up shares determine the share of every type if the treatments are substitutes, and they determine these shares up to one unknown share if the treatments are complements.

Our first set of results answers the first policy question and uses take-up alone. Under a common sign, the treatments are complements if offering one raises the take-up of the other, and they are substitutes if it lowers it. We then measure the part of joint take-up that is due to complementarity, defined as the share who use both when both are offered minus the share who would take up each treatment when it is offered alone. These results have direct implications for a policymaker who considers offering less. They give the share of participants who would stop using any treatment if only one treatment were offered. They also show what would happen if both treatments remained available but each person could use only one, provided that participants value the treatments as they did in the experiment. Nobody would stop if the treatments are substitutes. If they are complements, some participants may find neither treatment worth using without the other, and we bound the share who would stop.

The second policy question concerns outcomes, and answering it requires more structure. A participant who is offered a second treatment may start using it alone, add it to the first, switch to it, or start using both, and a comparison of two arms averages over these responses. To separate them, we let the complementarity term have a common size, specify the distribution of resistance up to a finite number of parameters, and use covariates that shift the values of the treatments. We also assume that mean outcomes under each option are additive in a function of the covariates and a function of resistance. This structure lets us estimate the marginal treatment effect, the average effect of moving from one option to another for participants with given covariates and given resistance. Many effects of interest are weighted averages of marginal treatment effects. They include the effects of using both treatments rather than one or neither on the participants who use both. They also include the interaction effect, which is the effect of using both minus the sum of the effects that each treatment would have on its own for the same participants.

Our second set of results uses these marginal treatment effects to answer the second policy question. In the model, a subsidy for one treatment raises the value of that treatment, and a subsidy for joint use raises the complementarity term. The policy-relevant treatment effect (PRTE) is the average effect of such a policy on the outcomes of the participants whose choices change, and the marginal policy-relevant treatment effect (MPRTE) is its limit as the policy change becomes small. Because each subsidy changes the choices of different participants, the MPRTE can differ across the three subsidies and from the average effect in the whole population. We estimate it separately for a subsidy for treatment 1, a subsidy for treatment 2, and a subsidy for joint use. A policymaker choosing among them can then compare what each achieves for the participants it moves.

We apply these results to the two experiments. The estimates of take-up point to substitutes in India and to complements in Jordan. In India, withdrawing livelihoods assistance would leave more participants without any treatment than withdrawing psychiatric care. For the participants who use both treatments, using both rather than neither lowers symptoms of depression for more than a year after recruitment, and we find no clear evidence that the two treatments strengthen or weaken each other's effects. When the average effect of a treatment does not vary with resistance, a subsidy for joint use yields the largest estimated improvement among the three subsidies. In Jordan, we estimate that complementarity accounts for only about one sixth of joint take-up. The estimates imply that most women who use both the voucher and the course would take up each of them on its own, so most of their joint use would arise even if using one treatment did not change the value of the other. We find no clear evidence that offering the voucher, the course, or both raised employment after the vouchers had expired.

\subsection{Related Research}\label{sec:1.1}\checksec{1.1}{\thesubsection}

Our paper relates to three literatures. The first is the literature on marginal treatment effects. In the framework of Heckman and Vytlacil (\citeyear{heckman1999}, \citeyear{heckman2005}), a person takes up a treatment when its value is high enough relative to an unobserved component of her choice. Mogstad and Torgovitsky (\citeyear{mogstad2018}, \citeyear{mogstad2024}) review this literature. We extend the framework to two treatments and a complementarity term. Our analysis of subsidies builds on Carneiro, Heckman, and Vytlacil (\citeyear{carneiro2010}, \citeyear{carneiro2011}), who study marginal policy changes. We take the limit that defines their marginal policy-relevant treatment effect for the value of each treatment and for the complementarity term. Several papers go beyond a single binary treatment and allow for more than two options and more than one dimension of unobserved heterogeneity (Kline and Walters \citeyear{kline2016}; Lee and Salanié \citeyear{lee2018}; Heckman and Pinto \citeyear{heckman2018}; Mountjoy \citeyear{mountjoy2022}). Among them, the two-dimensional model of Kline and Walters (\citeyear{kline2016}) is closest to our approach to estimation.

The second literature studies factorial experiments in which participants may decline what they are offered. Kormos, Lieli, and Huber (\citeyear{kormos2025}) study two interacting treatments with endogenous take-up. Their narrower bounds assume that offering the second treatment makes nobody stop using the first and that offering the first makes nobody start using the second. Blackwell and Pashley (\citeyear{blackwell2026}) work in a more general setting and bound effects for participants who comply with their assignment whatever else they are offered. Goff (\citeyear{goff2025}) derives the same nine response types from revealed preference in the same $2\times2$ design and uses the Indian experiment that we study in Section~\hyperref[sec:5]{5}. We differ from these papers in restricting the sign of complementarity and in using a model of marginal treatment effects, which together let us study policies that act on complementarity.

The third literature asks whether two goods are complements or substitutes, a long-standing question in the study of discrete choice. Gentzkow (\citeyear{gentzkow2007}) is a leading example, where identification comes from variables that shift the utility of one good only or from repeated choices by the same person. We use neither to learn the sign and rely on the design of the experiment. Under a common sign, a nonzero change in take-up reveals whether the treatments are complements or substitutes, and the take-up shares bound the part of joint take-up that is due to complementarity.

\subsection{Outline}\label{sec:1.2}\checksec{1.2}{\thesubsection}

Section~\hyperref[sec:2]{2} sets up the menus, the utilities, the take-up shares, and the response types. Section~\hyperref[sec:3]{3} studies take-up and the first policy question. Section~\hyperref[sec:4]{4} develops the model of choice and outcomes and ends with the second policy question, the effects of changing the value of a treatment or the complementarity term. Sections~\hyperref[sec:5]{5} and \hyperref[sec:6]{6} apply the results to the experiments in India and Jordan.

\section{Setup}\label{sec:2}\checksec{2}{\thesection}

This section describes the experiment and the choices that participants make in it. Section~\hyperref[sec:2.1]{2.1} presents the menus and the utilities and defines the take-up shares that the experiment reveals. Section~\hyperref[sec:2.2]{2.2} classifies participants into response types and introduces the assumption of a common sign of complementarity.

\subsection{Menus, Utilities, and Take-Up Shares}\label{sec:2.1}\checksec{2.1}{\thesubsection}

There are two treatments, $t=1,2$. A participant can use neither, treatment 1 only, treatment 2 only, or both, and we write these options as $0$, $1$, $2$, and $b$. Each participant $i$ is assigned a menu $M_i$, the set of options open to her. The four arms of a $2\times2$ experiment correspond to the menus $\{0\}$, $\{0,1\}$, $\{0,2\}$, and $\{0,1,2,b\}$. We call the last one the full menu and write it as $\text{\normalfont full}$ in subscripts and conditioning events. A participant who is offered both treatments may use one of them alone, which is why the full menu contains options $1$ and $2$.

Participant $i$ attaches a utility to each option,
\begin{equation*}
u_i(0)=0,\qquad u_i(t)=\delta_t-V_{it},\qquad
u_i(b)=(\delta_1-V_{i1})+(\delta_2-V_{i2})+\kappa_i .\tag{1}\label{eq:1}
\end{equation*}

Here $\delta_t$ is the value of treatment $t$, common to all participants, and $V_{it}$ is the unobserved resistance of participant $i$ to treatment $t$. The complementarity term $\kappa_i$ is the utility of using both treatments in excess of the sum of the utilities of using each alone. The two treatments are complements for participant $i$ if $\kappa_i>0$ and substitutes if $\kappa_i<0$. Only the difference $\delta_t-V_{it}$ matters for choice in Sections~\hyperref[sec:2]{2} and \hyperref[sec:3]{3}, and the value becomes a function of covariates in Section~\hyperref[sec:4]{4}.

The participant chooses the option in her menu with the highest utility, and $T_i$ denotes this choice. Each option $s\in\{0,1,2,b\}$ has a potential outcome $Y_i(s)$, and the observed outcome is $Y_i=Y_i(T_i)$. The data consist of $(M_i,T_i,Y_i)$ for a sample of participants. Throughout, complementarity refers to choices, that is, to $\kappa_i$. For outcomes we speak of the interaction effect, defined in Section~\hyperref[sec:4.1]{4.1}.

We first assume that the menus are assigned at random.

\Needspace{5\baselineskip}
\renewcommand{\FixedNumber}{2.1}
\begin{fixedassumption}[Random Assignment]\leavevmode\label{Assumption:2.1}\ignorespaces
The menu $M_i$ is independent of $(Y_i(0),\allowbreak Y_i(1),\allowbreak Y_i(2),\allowbreak Y_i(b),\allowbreak V_{i1},\allowbreak V_{i2},\kappa_i)$, and each of the four menus is assigned with positive probability.

\end{fixedassumption}

A lottery with the same probabilities for every participant satisfies this assumption by design.

\Needspace{5\baselineskip}
\renewcommand{\FixedNumber}{2.2}
\begin{fixedassumption}[Exclusion and No Interference]\leavevmode\label{Assumption:2.2}\ignorespaces
The potential outcomes and the utilities of participant $i$ do not depend on her own menu given the option she uses, and they do not depend on the menus of other participants.

\end{fixedassumption}

The assumption says that an offer affects outcomes only through the option used and that an option is worth the same whichever menu contains it. It allows any relation between resistance, the complementarity term, and potential outcomes. It rules out a direct effect of the offer.

\Needspace{5\baselineskip}
\renewcommand{\FixedNumber}{2.3}
\begin{fixedassumption}[No Ties]\leavevmode\label{Assumption:2.3}\ignorespaces
In every menu, the option with the highest utility is unique with probability one.

\end{fixedassumption}

This holds, for example, when resistance has a density and $\kappa_i$ takes a single value.

Random assignment makes the distribution of choices in each arm informative about all participants. For $t=1,2$, let $p_t^{\text{\normalfont solo}}=\mathbb{P}(T_i=t\mid M_i=\{0,t\})$ be the take-up of treatment $t$ when it is offered alone. For $s\in\{0,1,2,b\}$, let $p_s^{\text{\normalfont full}}=\mathbb{P}(T_i=s\mid M_i=\text{\normalfont full})$ be the share choosing option $s$ from the full menu. The take-up of treatment $t$ when both are offered counts those who use it alone and those who use both,
\begin{equation*}
p_t^{\text{\normalfont total}}=p_t^{\text{\normalfont full}}+p_b^{\text{\normalfont full}},\qquad
p_t^{\text{\normalfont shift}}=p_t^{\text{\normalfont total}}-p_t^{\text{\normalfont solo}} .\tag{2}\label{eq:2}
\end{equation*}

The shift $p_t^{\text{\normalfont shift}}$ is the change in the take-up of treatment $t$ caused by adding the other treatment to the menu. All of these shares are computed directly from the data.

\begin{figure}[htbp]
\centering
\renewcommand{\thefigure}{2}
\includegraphics[width=\linewidth,height=.68\textheight,keepaspectratio]{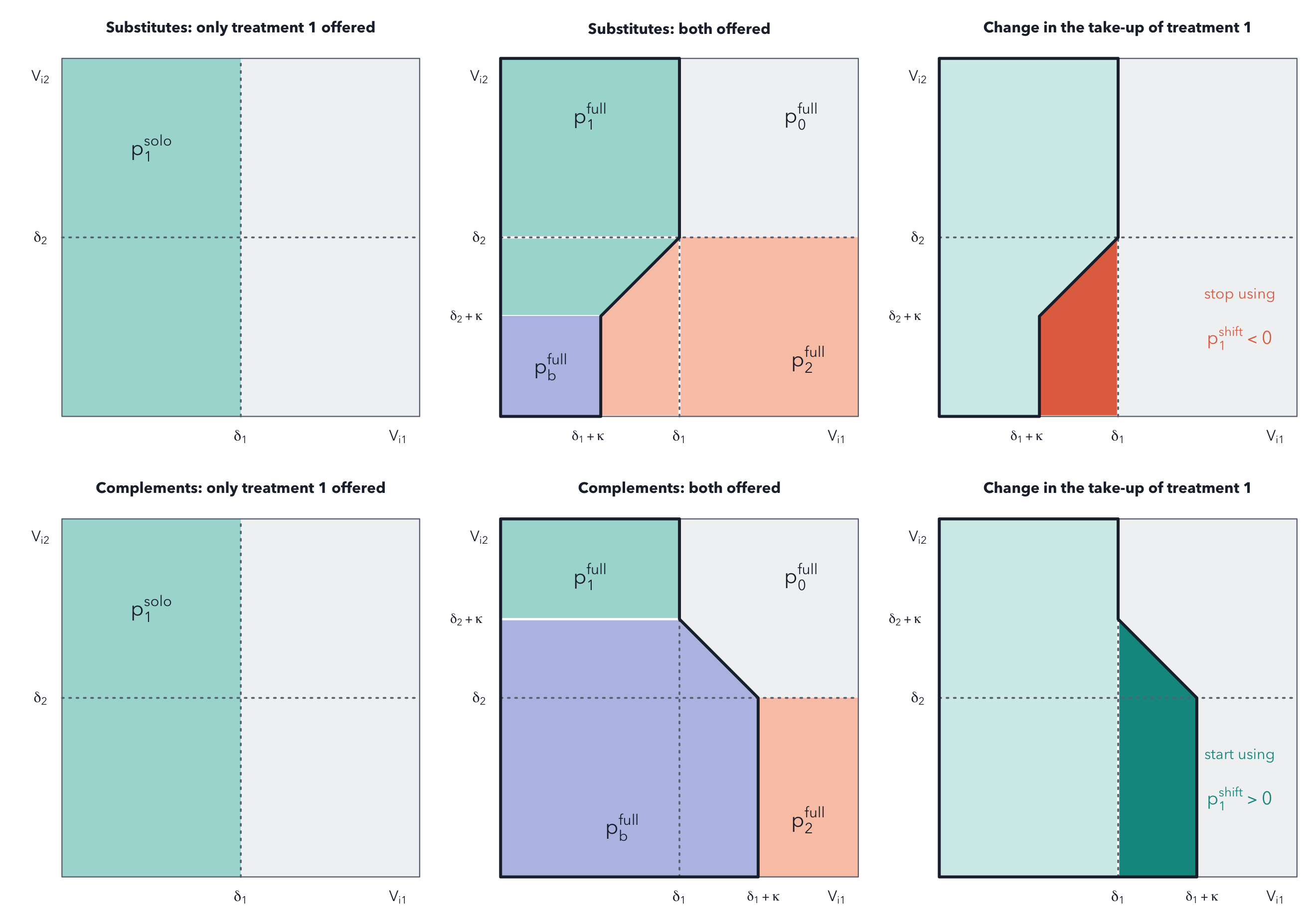}
\caption[]{\textbf{Take-Up of Treatment 1 With and Without the Offer of Treatment 2.} Note: Each panel is the plane of resistance to treatment 1 (horizontal) and to treatment 2 (vertical). The top row has a negative complementarity term for everyone (substitutes) and the bottom row a positive one (complements). Left panels: only treatment 1 is offered, and the shaded region has share $p_1^{\text{\normalfont solo}}$. Middle panels: both are offered, the regions have shares $p_s^{\text{\normalfont full}}$, and the outlined region has share $p_1^{\text{\normalfont total}}$. Right panels: participants who stop using treatment 1 (top, $p_1^{\text{\normalfont shift}}<0$) or start using it (bottom, $p_1^{\text{\normalfont shift}}>0$) when treatment 2 is added to the menu.}\label{fig:2}
\end{figure}

Figure~\hyperref[fig:2]{2} shows these shares in the plane of the two resistances for a complementarity term that is the same for everyone. Under substitutes, some participants who use treatment 1 when it is offered alone switch to using only treatment 2 once both are offered, and the take-up of treatment 1 falls. Under complements, some participants who decline treatment 1 when it is offered alone use both once both are offered, and the take-up of treatment 1 rises.

\let\savedFB\FloatBarrier\let\FloatBarrier\relax \subsection{Response Types and a Common Sign of Complementarity}\label{sec:2.2}\checksec{2.2}{\thesubsection}\let\FloatBarrier\savedFB

A response type records what a participant would choose from each menu that contains a treatment. We write it as a triple, the choice from $\{0,1\}$, the choice from $\{0,2\}$, and the choice from the full menu. A participant of type $(1,0,b)$, for example, takes up treatment 1 when it is offered alone, declines treatment 2 when it is offered alone, and uses both when both are offered.

\Needspace{5\baselineskip}
\renewcommand{\FixedNumber}{2.4}
\begin{fixedlemma}[Nine Response Types]\leavevmode\label{Lemma:2.4}\ignorespaces
Suppose that choices maximize the utilities in equation~(\hyperref[eq:1]{1}) and that Assumption~\hyperref[Assumption:2.3]{2.3} holds. Then every participant has one of nine response types, $(0,0,0)$, $(1,0,1)$, $(0,2,2)$, $(1,2,b)$, $(0,2,b)$, $(1,0,b)$, $(0,0,b)$, $(1,2,1)$, and $(1,2,2)$.

\end{fixedlemma}

\begin{figure}[htbp]
\centering
\renewcommand{\thefigure}{3}
\includegraphics[width=\linewidth,height=.68\textheight,keepaspectratio]{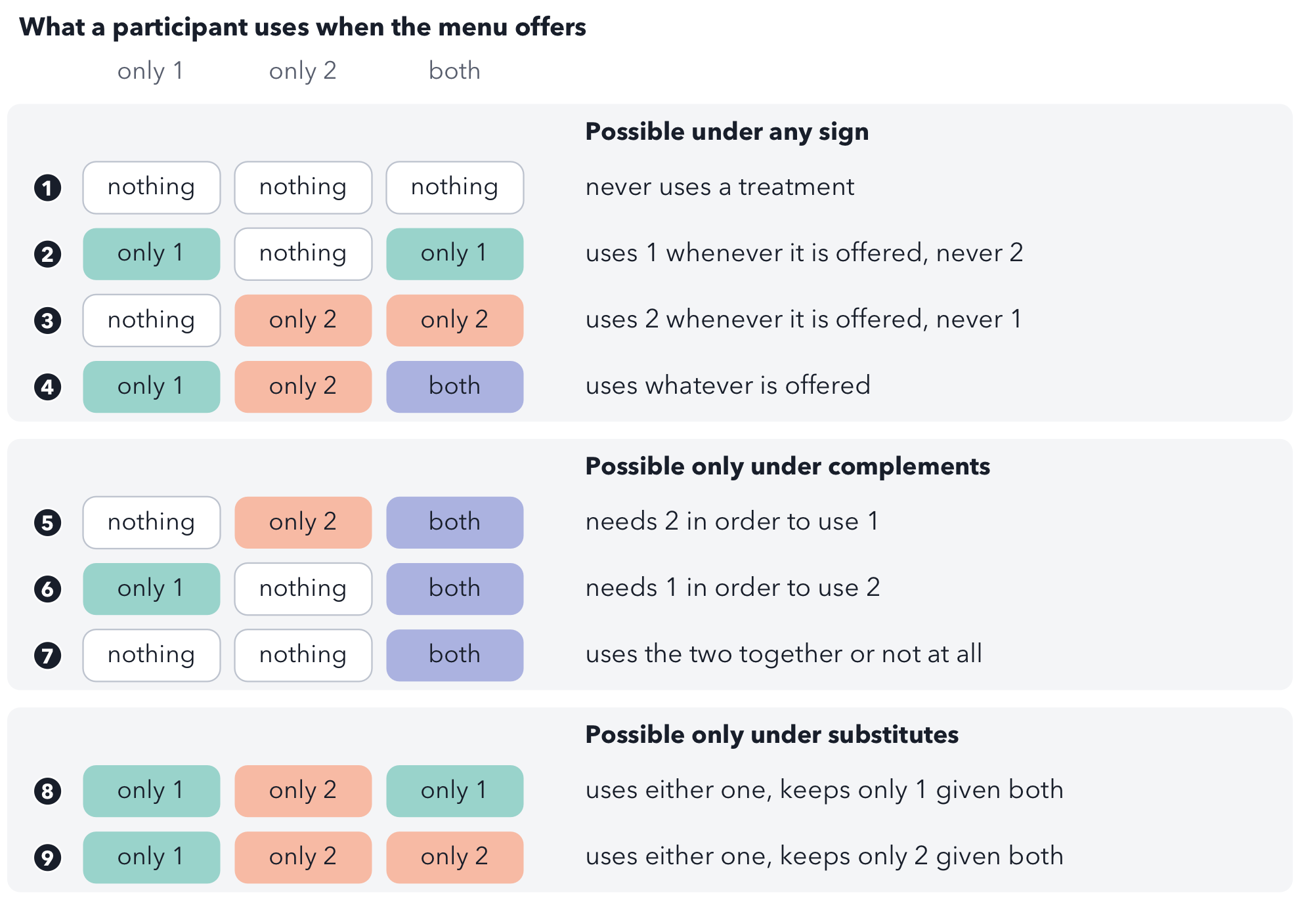}
\caption[]{\textbf{The Nine Response Types.} Note: The three tiles in each row give the choice from the menus $\{0,1\}$, $\{0,2\}$, and $\{0,1,2,b\}$. The groups give the sign of the complementarity term that the type requires.}\label{fig:3}
\end{figure}

All other triples contradict revealed preference. A participant who chooses option $1$ from the full menu prefers it to option $0$, so she also takes up treatment 1 when it is offered alone. A participant who chooses $0$ from the full menu declines each treatment when it is offered alone. Choosing $b$ from the full menu is compatible with any pair of choices from the two smaller menus, which gives four types. Figure~\hyperref[fig:3]{3} shows the nine types with the numbers used in the other figures.

The sign that each type requires follows from equation~(\hyperref[eq:1]{1}). A participant of type 5 has $u_i(1)<0$ and prefers $b$ to $2$, so $u_i(1)+\kappa_i>0$ and hence $\kappa_i>0$. The same argument applies to types 6 and 7. A participant of type 8 has $u_i(2)>0$ and prefers $1$ to $b$, so $u_i(2)+\kappa_i<0$ and hence $\kappa_i<0$, and likewise for type 9. Types 1 to 4 are compatible with any value of $\kappa_i$. Types 5 to 9 are the participants for whom the offer of one treatment changes the use of the other.

The experiment provides five take-up shares that can vary freely. They are $p_1^{\text{\normalfont solo}}$, $p_2^{\text{\normalfont solo}}$, and three of the four shares $p_0^{\text{\normalfont full}}$, $p_1^{\text{\normalfont full}}$, $p_2^{\text{\normalfont full}}$, and $p_b^{\text{\normalfont full}}$, since these four sum to one. The shares of the nine response types also sum to one, which leaves eight unknowns. The type shares are therefore not determined without a further restriction.

\Needspace{5\baselineskip}
\renewcommand{\FixedNumber}{2.5}
\begin{fixedassumption}[Common Sign of Complementarity]\leavevmode\label{Assumption:2.5}\ignorespaces
Either $\kappa_i\ge0$ for all participants or $\kappa_i\le0$ for all participants, with probability one.

\end{fixedassumption}

The assumption restricts only the sign. The size of $\kappa_i$ may differ across participants, and it may be related to resistance and to potential outcomes. The assumption has the testable implication that the two shifts $p_1^{\text{\normalfont shift}}$ and $p_2^{\text{\normalfont shift}}$ cannot have opposite signs (Theorem~\hyperref[Theorem:3.1]{3.1}). The estimates satisfy this restriction in both experiments, since the two shifts are $-4.5$ and $-8.2$ percentage points in India and 0.7 and 5.8 points in Jordan. The data thus give no evidence against the restriction, although the 95 percent intervals in Sections~\hyperref[sec:5.2]{5.2} and \hyperref[sec:6.2]{6.2} also contain shifts of opposite signs. Proposition~\hyperref[Proposition:B.2]{B.2} gives the results on take-up that hold without a common sign, when $\kappa_i$ may be positive for some participants and negative for others, and Sections~\hyperref[sec:5.2]{5.2} and \hyperref[sec:6.2]{6.2} report the resulting range for the part of joint take-up due to complementarity.

Under Assumption~\hyperref[Assumption:2.5]{2.5} some response types are absent, and the shares of the others follow from the take-up shares, up to the share of type 7 under complements. We call type 7 the only-both type, because a participant of this type uses a treatment only when both are offered, and we write its share as $p_b^{\text{\normalfont only}}=\mathbb{P}\{(0,0,b)\}$. No arm shows this share directly, because such a participant uses both treatments under the full menu, as types 4, 5, and 6 do.

\Needspace{5\baselineskip}
\renewcommand{\FixedNumber}{2.6}
\begin{fixedlemma}[Shares of the Response Types]\leavevmode\label{Lemma:2.6}\ignorespaces
Suppose Assumptions~\hyperref[Assumption:2.1]{2.1} through \hyperref[Assumption:2.3]{2.3} hold.

(i) If $\kappa_i\le0$ for all participants, types 5, 6, and 7 have zero share, and the other types have shares
\begin{equation*}
\begin{aligned}
\mathbb{P}\{(0,0,0)\}&=p_0^{\text{\normalfont full}},&
\mathbb{P}\{(1,2,b)\}&=p_b^{\text{\normalfont full}},\\
\mathbb{P}\{(1,0,1)\}&=p_1^{\text{\normalfont full}}+p_2^{\text{\normalfont shift}},&
\mathbb{P}\{(1,2,1)\}&=-p_2^{\text{\normalfont shift}},\\
\mathbb{P}\{(0,2,2)\}&=p_2^{\text{\normalfont full}}+p_1^{\text{\normalfont shift}},&
\mathbb{P}\{(1,2,2)\}&=-p_1^{\text{\normalfont shift}} .
\end{aligned}
\end{equation*}

(ii) If $\kappa_i\ge0$ for all participants, types 8 and 9 have zero share, type 7 has share $p_b^{\text{\normalfont only}}$, and the other types have shares
\begin{equation*}
\begin{aligned}
\mathbb{P}\{(0,0,0)\}&=p_0^{\text{\normalfont full}},&
\mathbb{P}\{(1,2,b)\}&=p_b^{\text{\normalfont full}}-p_1^{\text{\normalfont shift}}-p_2^{\text{\normalfont shift}}+p_b^{\text{\normalfont only}},\\
\mathbb{P}\{(1,0,1)\}&=p_1^{\text{\normalfont full}},&
\mathbb{P}\{(0,2,b)\}&=p_1^{\text{\normalfont shift}}-p_b^{\text{\normalfont only}},\\
\mathbb{P}\{(0,2,2)\}&=p_2^{\text{\normalfont full}},&
\mathbb{P}\{(1,0,b)\}&=p_2^{\text{\normalfont shift}}-p_b^{\text{\normalfont only}} .
\end{aligned}
\end{equation*}

\end{fixedlemma}

\begin{figure}[htbp]
\centering
\renewcommand{\thefigure}{4}
\includegraphics[width=\linewidth,height=.68\textheight,keepaspectratio]{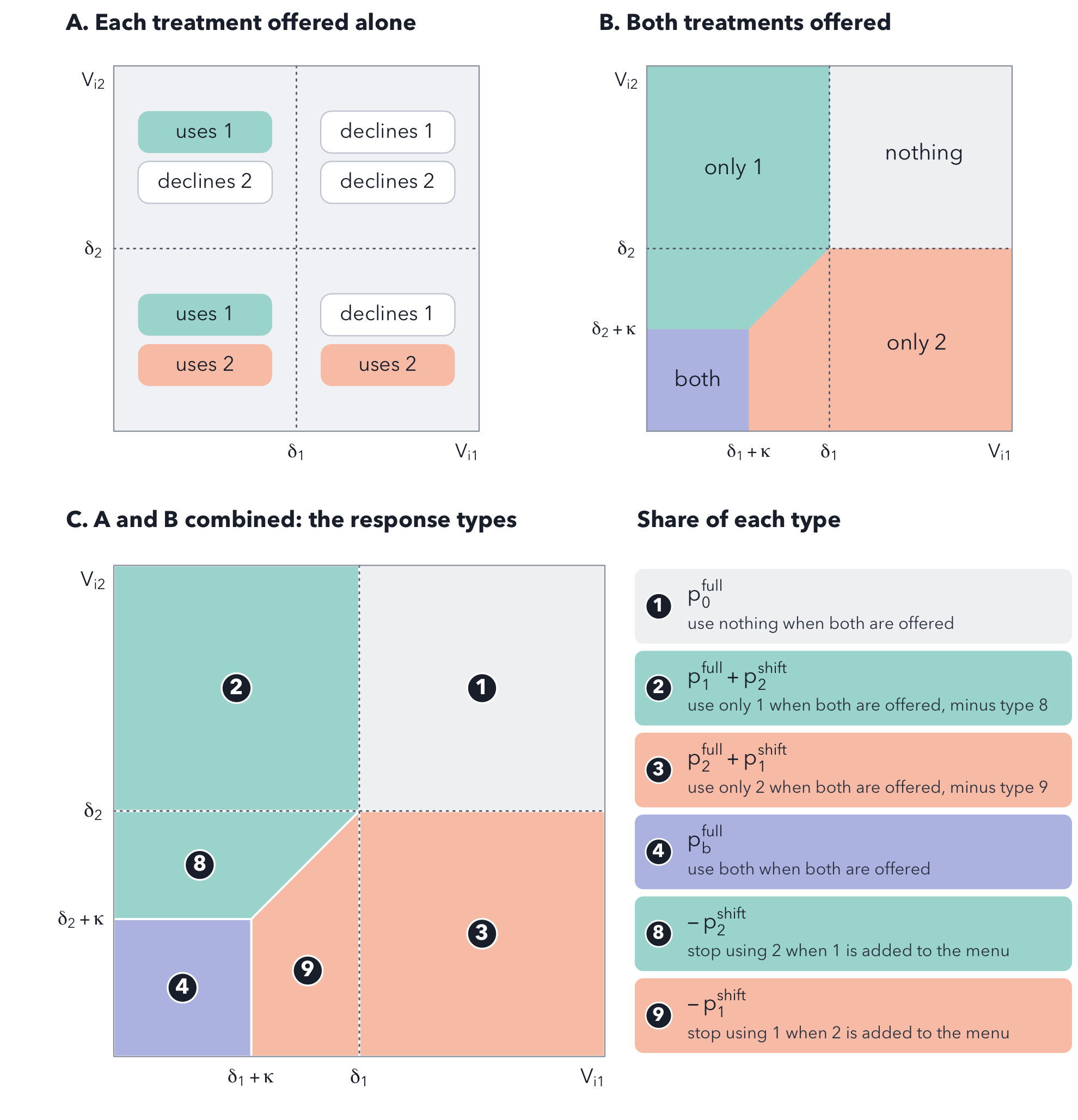}
\caption[]{\textbf{Response Types and Their Shares Under Substitutes.} Note: Each square is the plane of resistance to treatment 1 (horizontal) and to treatment 2 (vertical), drawn for a negative complementarity term $\kappa$ that is the same for everyone. Panel A: the choice when each treatment is offered alone. Panel B: the choice when both are offered. Panel C: the regions of panels A and B combined, colored by the choice when both are offered. The numbers are the types of Figure~\hyperref[fig:3]{3}, and the boxes give their shares from part (i) of Lemma~\hyperref[Lemma:2.6]{2.6}.}\label{fig:4}
\end{figure}

\begin{figure}[htbp]
\centering
\renewcommand{\thefigure}{5}
\includegraphics[width=\linewidth,height=.68\textheight,keepaspectratio]{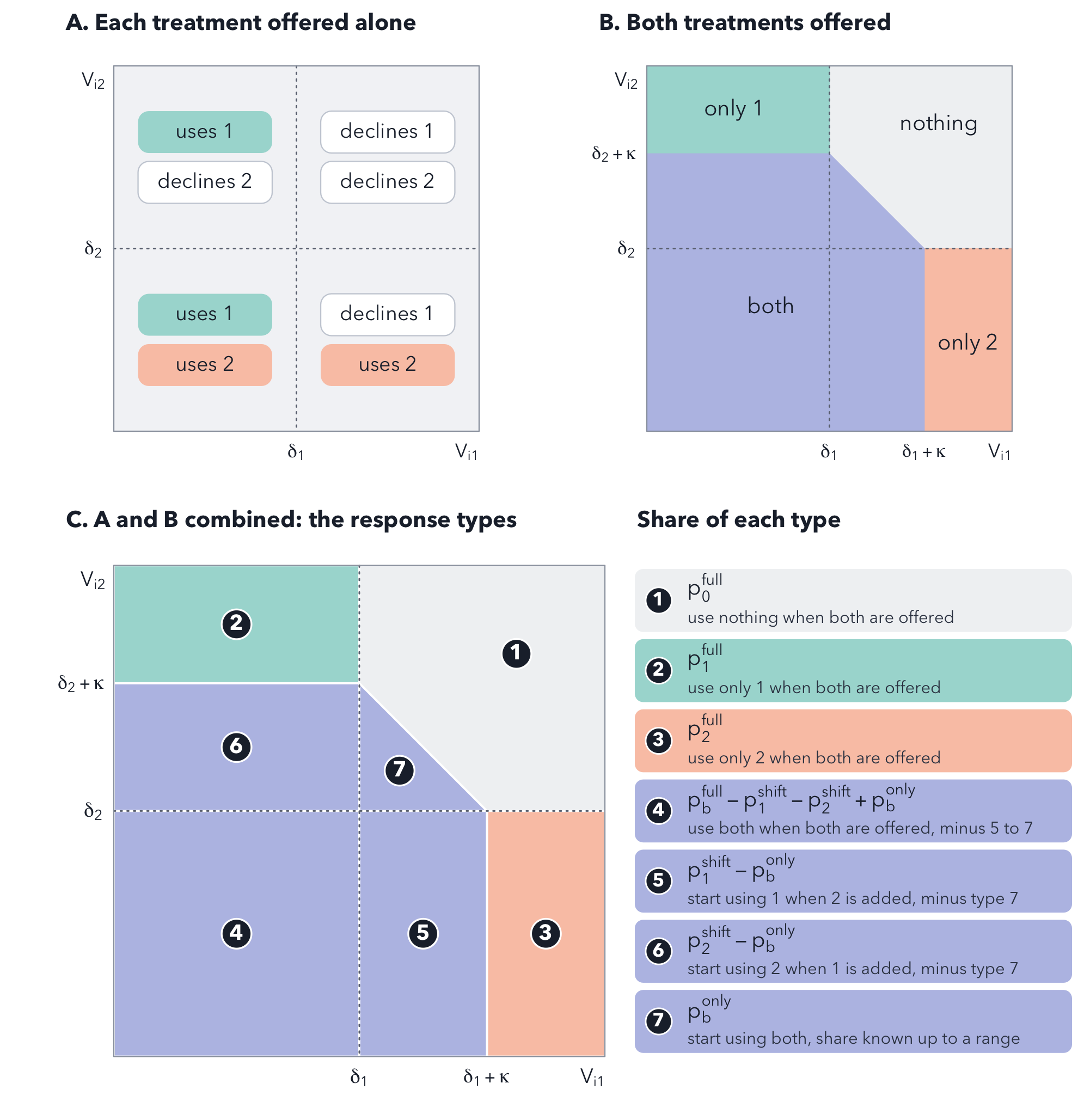}
\caption[]{\textbf{Response Types and Their Shares Under Complements.} Note: The panels are those of Figure~\hyperref[fig:4]{4}, drawn for a positive complementarity term $\kappa$ that is the same for everyone. Types 4, 5, 6, and 7 use both treatments when both are offered. The boxes give the shares from part (ii) of Lemma~\hyperref[Lemma:2.6]{2.6}. The take-up shares give only a range for the share of type 7.}\label{fig:5}
\end{figure}

Under substitutes the take-up shares determine the share of every type. Under complements they determine the shares up to one number, the share of the only-both type, for which Theorem~\hyperref[Theorem:3.2]{3.2} gives a range.

The shares come from counting who uses treatment 1 in each menu. If $\kappa_i\le0$ for everyone, the participants who use treatment 1 when it is offered alone are types 2, 4, 8, and 9, and those who use it when both are offered are types 2, 4, and 8. The difference is type 9, so its share is $-p_1^{\text{\normalfont shift}}$. If $\kappa_i\ge0$ for everyone, the first group consists of types 2, 4, and 6 and the second of types 2, 4, 5, 6, and 7, so types 5 and 7 together have share $p_1^{\text{\normalfont shift}}$. The same count for treatment 2 and the four shares of the full menu give the other shares. Figures~\hyperref[fig:4]{4} and \hyperref[fig:5]{5} show this count in the plane of the two resistances.

\section{Complementarity in Treatment Take-Up}\label{sec:3}\checksec{3}{\thesection}

This section studies what take-up alone reveals about complementarity. Section~\hyperref[sec:3.1]{3.1} shows when take-up reveals its sign. Section~\hyperref[sec:3.2]{3.2} measures the part of joint take-up that is due to it. Section~\hyperref[sec:3.3]{3.3} asks how many participants would stop using any treatment if one of the treatments were withdrawn.

\subsection{The Sign of Complementarity}\label{sec:3.1}\checksec{3.1}{\thesubsection}

Adding treatment 2 to the menu changes the use of treatment 1 for three response types. Types 5 and 7 start using treatment 1, and type 9 stops. By Assumption~\hyperref[Assumption:2.1]{2.1}, the shares of the types are the same in every arm, so
\begin{equation*}
p_1^{\text{\normalfont shift}}=\mathbb{P}\{(0,2,b)\}+\mathbb{P}\{(0,0,b)\}-\mathbb{P}\{(1,2,2)\},\quad
p_2^{\text{\normalfont shift}}=\mathbb{P}\{(1,0,b)\}+\mathbb{P}\{(0,0,b)\}-\mathbb{P}\{(1,2,1)\} .\tag{3}\label{eq:3}
\end{equation*}

The two shifts on the left are computed directly from the data by equation~(\hyperref[eq:2]{2}), while no arm shows the type shares on the right. Each shift is a net change. Without a restriction on the complementarity term, a small shift is compatible with many participants starting and many stopping. Under Assumption~\hyperref[Assumption:2.5]{2.5} only one of the two movements occurs, and the shift counts the participants who move.

\Needspace{5\baselineskip}
\renewcommand{\FixedNumber}{3.1}
\begin{fixedtheorem}[Sign of Complementarity]\leavevmode\label{Theorem:3.1}\ignorespaces
Suppose Assumptions~\hyperref[Assumption:2.1]{2.1} through \hyperref[Assumption:2.3]{2.3} hold. If $\kappa_i\ge0$ for all participants, then $p_1^{\text{\normalfont shift}}\ge0$ and $p_2^{\text{\normalfont shift}}\ge0$. If $\kappa_i\le0$ for all participants, then $p_1^{\text{\normalfont shift}}\le0$ and $p_2^{\text{\normalfont shift}}\le0$. Hence, under Assumption~\hyperref[Assumption:2.5]{2.5}, if either shift is positive then $\kappa_i\ge0$ for all participants, and if either shift is negative then $\kappa_i\le0$ for all participants. If both shifts are zero, the take-up shares reveal neither the sign nor the size of $\kappa_i$.

\end{fixedtheorem}

The reason is that complementarity moves everyone in the same direction. Suppose $\kappa_i\ge0$ and participant $i$ takes up treatment 1 when it is offered alone, so $u_i(1)>0$. When treatment 2 is added, option $b$ is worth at least $u_i(1)+u_i(2)$, which exceeds $u_i(2)$, so she does not move to treatment 2 only, and she continues to use treatment 1, alone or with treatment 2. Nobody stops, and some participants may start. If $\kappa_i\le0$ and she declines treatment 1 when it is offered alone, then $u_i(b)\le u_i(1)+u_i(2)<u_i(2)$, so she uses neither option that contains treatment 1. Nobody starts, and some participants may stop.

\subsection{Joint Take-Up Due to Complementarity}\label{sec:3.2}\checksec{3.2}{\thesubsection}

How much of joint take-up is due to complementarity? The answer can be written in terms of the take-up shares and the share of the only-both type, $p_b^{\text{\normalfont only}}$, which no arm shows directly. The sign of complementarity determines what the take-up shares reveal about it.

To measure how much of joint take-up is due to complementarity, we compare it with the joint take-up that would occur without the complementarity term. Let
\begin{equation*}
p_b^{\text{\normalfont solo}}=\mathbb{P}(\delta_1-V_{i1}>0,\ \delta_2-V_{i2}>0)
\end{equation*}
be the share of participants who would take up each treatment when it is offered alone. These are types 4, 8, and 9. If $\kappa_i$ were zero for everyone, a participant would use both treatments under the full menu exactly when each has positive utility on its own, and the share using both would be $p_b^{\text{\normalfont solo}}$. The difference $p_b^{\text{\normalfont full}}-p_b^{\text{\normalfont solo}}$ is therefore the part of joint take-up due to complementarity. Under a common sign, it is positive when complementarity brings in participants who would decline at least one treatment offered alone, and negative when participants who would take up each treatment on its own use only one of them. The share $p_b^{\text{\normalfont solo}}$ is not observed, because no participant is offered each treatment alone in turn.

\Needspace{5\baselineskip}
\renewcommand{\FixedNumber}{3.2}
\begin{fixedtheorem}[Joint Take-Up Due to Complementarity]\leavevmode\label{Theorem:3.2}\ignorespaces
Suppose Assumptions~\hyperref[Assumption:2.1]{2.1} through \hyperref[Assumption:2.3]{2.3} hold. Then
\begin{equation*}
p_b^{\text{\normalfont full}}-p_b^{\text{\normalfont solo}}=p_1^{\text{\normalfont shift}}+p_2^{\text{\normalfont shift}}-p_b^{\text{\normalfont only}} .\tag{4}\label{eq:4}
\end{equation*}

(i) If $\kappa_i\le0$ for all participants, then $p_b^{\text{\normalfont only}}=0$, and hence
\begin{equation*}
p_b^{\text{\normalfont full}}-p_b^{\text{\normalfont solo}}=p_1^{\text{\normalfont shift}}+p_2^{\text{\normalfont shift}} .
\end{equation*}

(ii) If $\kappa_i\ge0$ for all participants, then
\begin{equation*}
p_b^{\text{\normalfont only}}\in
\Bigl[\max\{0,\ p_1^{\text{\normalfont shift}}+p_2^{\text{\normalfont shift}}-p_b^{\text{\normalfont full}}\},\ \min\{p_1^{\text{\normalfont shift}},\,p_2^{\text{\normalfont shift}}\}\Bigr],
\end{equation*}
and hence
\begin{equation*}
p_b^{\text{\normalfont full}}-p_b^{\text{\normalfont solo}}\in
\Bigl[\max\{p_1^{\text{\normalfont shift}},\,p_2^{\text{\normalfont shift}}\},\ \min\{p_1^{\text{\normalfont shift}}+p_2^{\text{\normalfont shift}},\,p_b^{\text{\normalfont full}}\}\Bigr].
\end{equation*}

Both intervals are sharp given the take-up shares.

\end{fixedtheorem}

\begin{figure}[htbp]
\centering
\renewcommand{\thefigure}{6}
\includegraphics[width=\linewidth,height=.68\textheight,keepaspectratio]{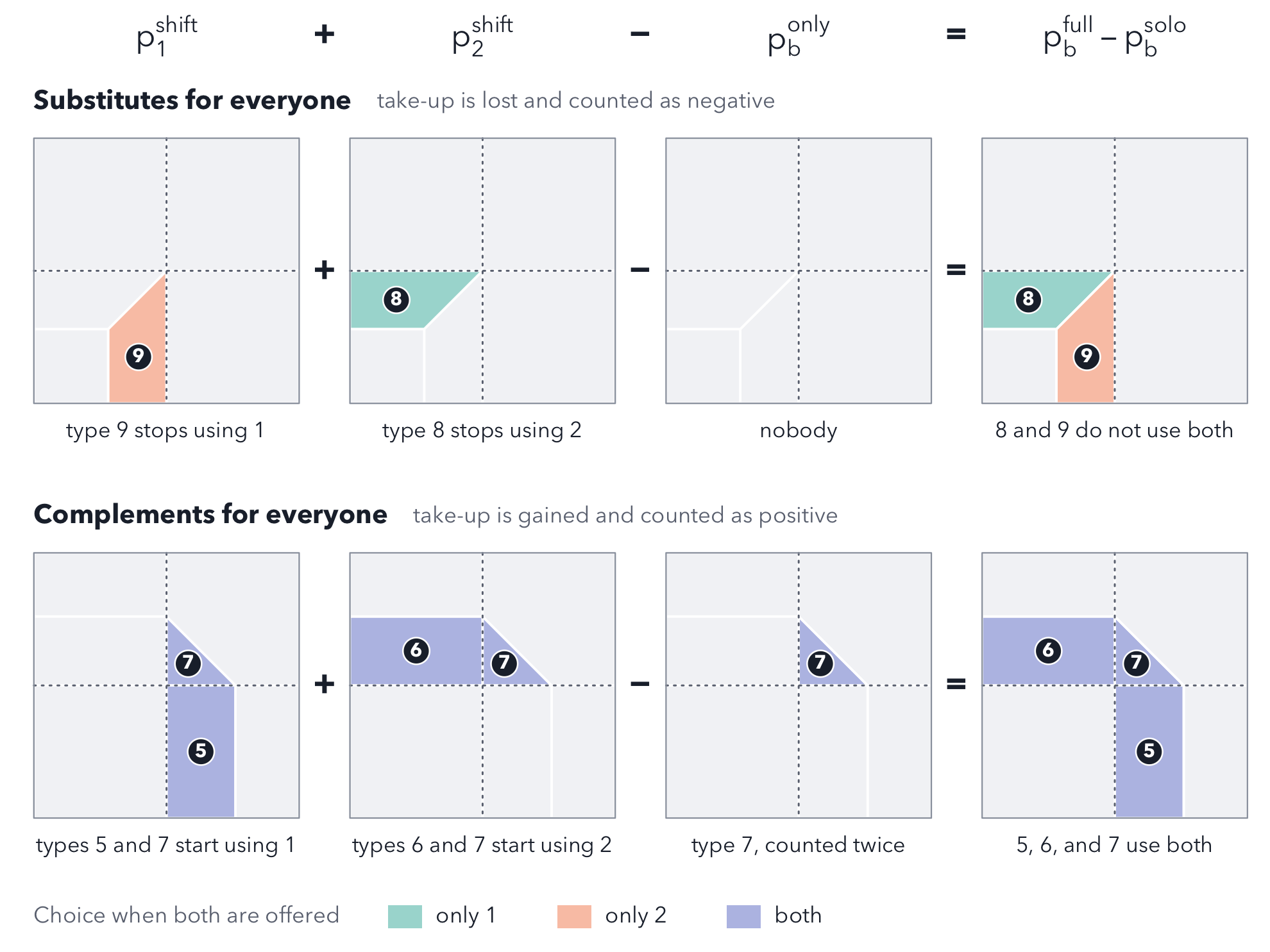}
\caption[]{\textbf{Counting the Participants Behind Theorem 3.2.} Note: Each square is the plane of resistance to treatment 1 (horizontal) and to treatment 2 (vertical), divided into the regions of Figures~\hyperref[fig:4]{4} and \hyperref[fig:5]{5}. The numbers are response types. In each row, the first two squares show the participants who change their use of a treatment when the other is added to the menu, the third shows the only-both type, and the fourth shows the participants whose joint use is lost or gained because of complementarity. Top: under substitutes, types 8 and 9 each appear in one shift, and nobody is of the only-both type. Bottom: under complements, type 7 appears in both shifts, so its share is subtracted once.}\label{fig:6}
\end{figure}

Figure~\hyperref[fig:6]{6} shows why the answer is a single number for substitutes and a range for complements. Under substitutes nobody is of the only-both type, so $p_b^{\text{\normalfont only}}=0$. A participant of this type would decline each treatment offered alone, which means $u_i(1)<0$ and $u_i(2)<0$. With $\kappa_i\le0$ she would then have $u_i(b)=u_i(1)+u_i(2)+\kappa_i<0$, and she would use nothing when both are offered. The participants who would take up each treatment on its own are types 4, 8, and 9. Type 4 uses both under the full menu, type 8 keeps only treatment 1, and type 9 keeps only treatment 2. Each of types 8 and 9 appears in exactly one shift, so the two shifts add up to the loss in joint take-up.

Under complements, the participants who use both under the full menu are types 4, 5, 6, and 7, and only type 4 would take up each treatment on its own. Types 5 and 6 each appear in one shift, and type 7 appears in both. Adding the two shifts counts type 7 twice, and the take-up shares give only a range for its share $p_b^{\text{\normalfont only}}$. The lower bound on $p_b^{\text{\normalfont full}}-p_b^{\text{\normalfont solo}}$ corresponds to the largest possible share of type 7 and the upper bound to the smallest.

\begin{figure}[htbp]
\centering
\renewcommand{\thefigure}{7}
\includegraphics[width=\linewidth,height=.68\textheight,keepaspectratio]{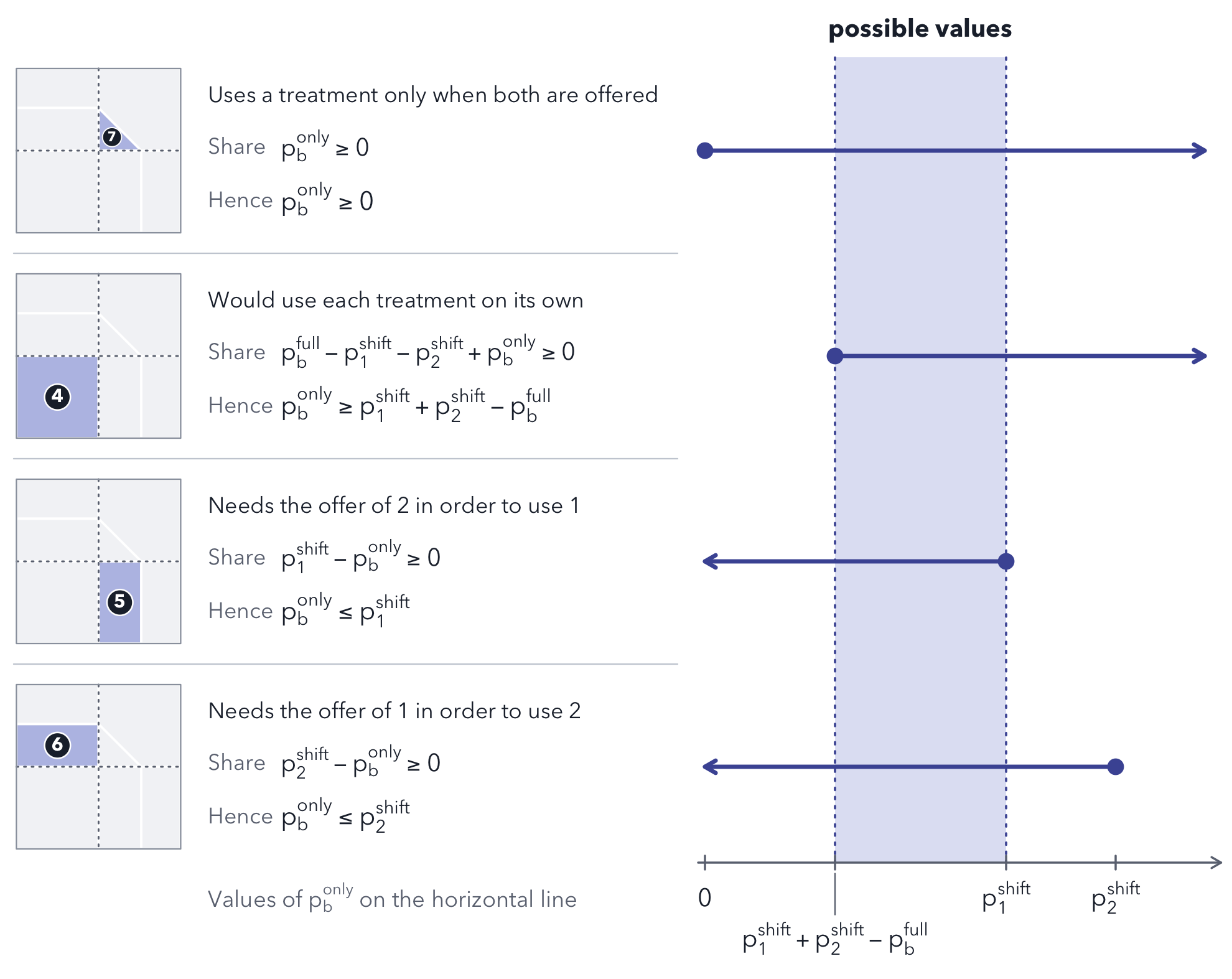}
\caption[]{\textbf{How the Bounds on the Share of the Only-Both Type Arise Under Complements.} Note: Each row is a response type that uses both treatments when both are offered. The square marks the region of the type in Figure~\hyperref[fig:5]{5}. The formulas give its share and what a nonnegative share requires of $p_b^{\text{\normalfont only}}$, and the line on the right is the set of values that meet the requirement. The shaded band contains the values that meet all four. The figure is schematic and drawn for $p_1^{\text{\normalfont shift}}<p_2^{\text{\normalfont shift}}$ and a positive lower bound.}\label{fig:7}
\end{figure}

The bounds on $p_b^{\text{\normalfont only}}$ under complements come from the requirement that the shares of types 4, 5, 6, and 7 in part (ii) of Lemma~\hyperref[Lemma:2.6]{2.6} be nonnegative. Figure~\hyperref[fig:7]{7} shows the four requirements next to the regions of the types. The lower bound is positive when the two solo take-up shares together fall short of the share who use something under the full menu, since
\begin{equation*}
p_1^{\text{\normalfont shift}}+p_2^{\text{\normalfont shift}}-p_b^{\text{\normalfont full}}=(1-p_0^{\text{\normalfont full}})-(p_1^{\text{\normalfont solo}}+p_2^{\text{\normalfont solo}}) .
\end{equation*}

In that case some participants must decline each treatment offered alone and still use both.

Sharpness in part (ii) means that every value in the two intervals arises for some distribution of resistance and of a nonnegative complementarity term that produces the observed take-up shares. Proposition~\hyperref[Proposition:B.2]{B.2} in Appendix~\hyperref[sec:B.2]{B.2} gives the ranges of the same two quantities without a common sign.

\subsection{Withdrawing a Treatment}\label{sec:3.3}\checksec{3.3}{\thesubsection}

Suppose that the policymaker considers withdrawing one of the treatments after the experiment, so that the menu becomes $\{0,t\}$. A less drastic change keeps both treatments available and limits each person to one, so that the menu becomes $\{0,1,2\}$. We ask how far take-up would fall, that is, how many of the participants who use something under the full menu would then use nothing. The first menu is an arm of the experiment. The second is not, and we need an assumption about how participants would choose from it.

\Needspace{5\baselineskip}
\renewcommand{\FixedNumber}{3.3}
\begin{fixedassumption}[Choice from the Restricted Menu]\leavevmode\label{Assumption:3.3}\ignorespaces
Participants who are offered the menu $\{0,1,2\}$ choose the option with the highest utility in equation~(\hyperref[eq:1]{1}), with the same utilities as in the experiment.

\end{fixedassumption}

The assumption extends the exclusion in Assumption~\hyperref[Assumption:2.2]{2.2} to a menu that the experiment does not contain, and the data cannot check it.

The share of the only-both type answers this question for the menu $\{0,1,2\}$. A participant uses nothing under that menu exactly when she would decline each treatment offered alone, and this is true of types 1 and 7. Type 1 uses nothing under the full menu as well. Type 7, the only-both type, uses both treatments under the full menu and nothing once she is limited to one. The participants who stop are therefore the only-both type, and their share is $p_b^{\text{\normalfont only}}$.

\Needspace{5\baselineskip}
\renewcommand{\FixedNumber}{3.4}
\begin{fixedcorollary}[Withdrawing a Treatment]\leavevmode\label{Corollary:3.4}\ignorespaces
Suppose Assumptions~\hyperref[Assumption:2.1]{2.1} through \hyperref[Assumption:2.3]{2.3} hold.

(i) For $t=1,2$, the share of participants who use a treatment under the full menu and use nothing under the menu $\{0,t\}$ equals $1-p_0^{\text{\normalfont full}}-p_t^{\text{\normalfont solo}}$.

(ii) Suppose also that Assumption~\hyperref[Assumption:3.3]{3.3} holds. The share of participants who use a treatment under the full menu and use nothing under the menu $\{0,1,2\}$ equals $p_b^{\text{\normalfont only}}$. It is zero if $\kappa_i\le0$ for all participants, and it has the sharp bounds of Theorem~\hyperref[Theorem:3.2]{3.2}(ii) if $\kappa_i\ge0$ for all participants.

\end{fixedcorollary}

\begin{figure}[htbp]
\centering
\renewcommand{\thefigure}{8}
\includegraphics[width=\linewidth,height=.68\textheight,keepaspectratio]{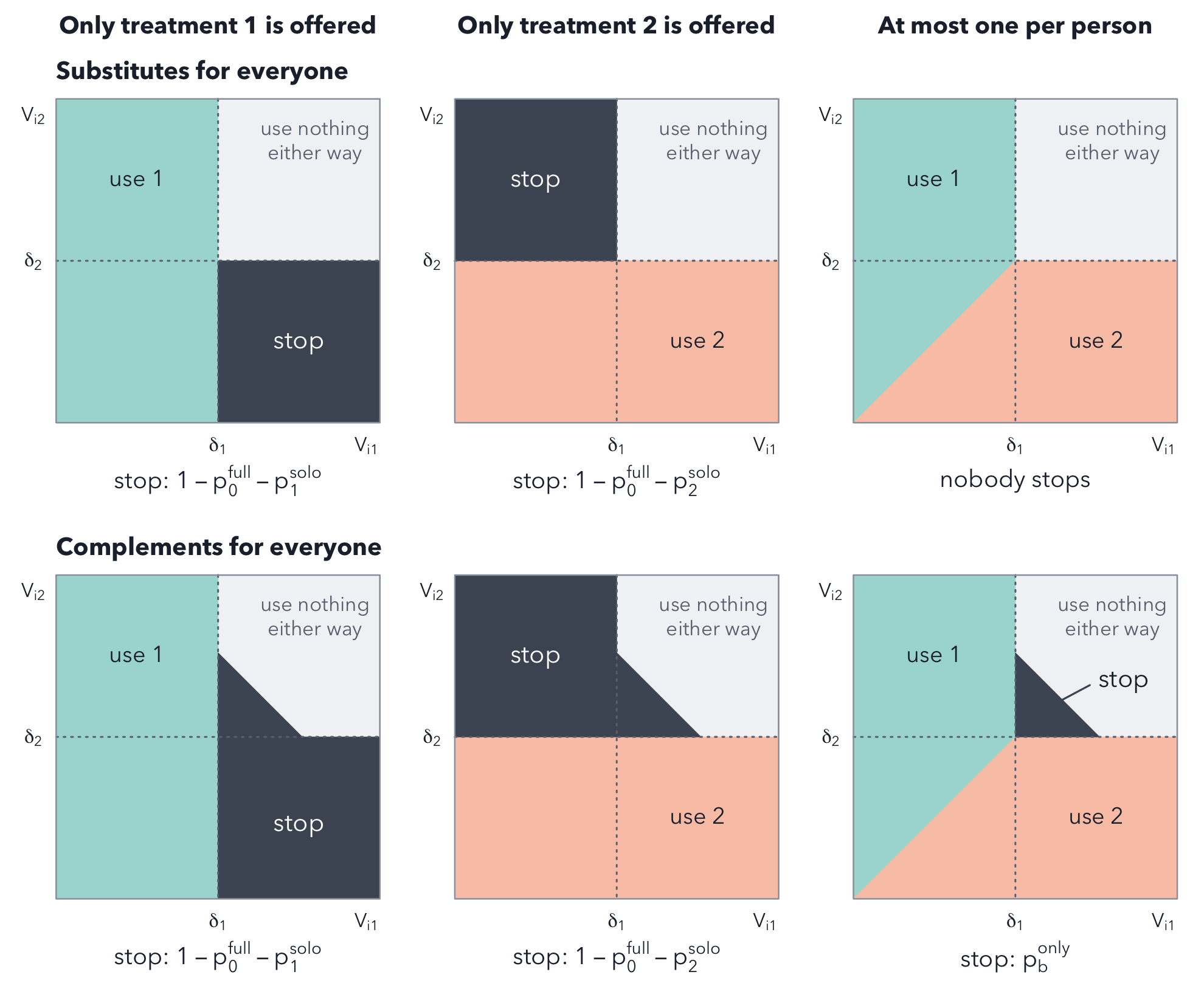}
\caption[]{\textbf{Participants Who Stop Using Any Treatment When a Treatment Is Withdrawn or Use Is Limited to One.} Note: Each square is the plane of resistance to treatment 1 (horizontal) and to treatment 2 (vertical). Top: substitutes for everyone. Bottom: complements for everyone. The dark gray region contains the participants who use something under the full menu and nothing after the change, the green and orange regions those who use treatment 1 and treatment 2 after the change, and the light gray region those who use nothing under either menu. Left: only treatment 1 is offered. Middle: only treatment 2 is offered. Right: both are offered, and each person may use at most one. The share of participants who stop is given below each square.}\label{fig:8}
\end{figure}

Part (i) needs no assumption on the sign. A participant who uses nothing under the full menu also uses nothing under $\{0,t\}$, so the share $1-p_t^{\text{\normalfont solo}}$ who decline treatment $t$ offered alone contains the share $p_0^{\text{\normalfont full}}$ who never use anything, and the rest use something under the full menu. In part (ii) the sign matters. Under substitutes, everyone who uses something under the full menu would also take up at least one of the treatments on its own, so a limit of one treatment per person makes nobody stop. Under complements, the participants who find neither treatment worth using without the other stop. Figure~\hyperref[fig:8]{8} shows the participants who stop in each case.

\section{Complementarity and Treatment Effects on Outcomes}\label{sec:4}\checksec{4}{\thesection}

This section studies the effects of the treatments on outcomes. Section~\hyperref[sec:4.1]{4.1} defines the marginal treatment effect and the treatment effects that are averages of it. Section~\hyperref[sec:4.2]{4.2} adds assumptions under which marginal treatment effects are identified and can be estimated. Section~\hyperref[sec:4.3]{4.3} turns to the second policy question and studies policies that change the value of a treatment or the complementarity term.

\subsection{Marginal Treatment Effects}\label{sec:4.1}\checksec{4.1}{\thesubsection}

We are interested in several effects. Some concern the participants who use both treatments, and others the participants whose choices change under a policy. The marginal treatment effect puts them in one framework. Each effect is an average of the same function over a different group of participants, so estimating that function and the choice model gives all of them.

To define the marginal treatment effect, we add covariates and an assumption about how they enter choices. Let $X_i$ be a vector of covariates determined before assignment, which takes finitely many values, and write $V_i=(V_{i1},V_{i2})'$.

\Needspace{5\baselineskip}
\renewcommand{\FixedNumber}{4.1}
\begin{fixedassumption}[Covariates and Choice]\leavevmode\label{Assumption:4.1}\ignorespaces
(i) The menu $M_i$ is independent of $(X_i,\allowbreak Y_i(0),\allowbreak Y_i(1),\allowbreak Y_i(2),\allowbreak Y_i(b),\allowbreak V_i)$, and each menu is assigned with positive probability.

(ii) Utilities are given by equation~(\hyperref[eq:1]{1}) with $\delta_t(X_i)$ in place of $\delta_t$ and with $\kappa_i=\kappa$ for all participants.

(iii) The resistance $V_i$ is independent of $X_i$ and has a density that is continuous and positive everywhere.

\end{fixedassumption}

Part (i) restates random assignment with covariates. With stratified assignment it holds within strata, and the strata are functions of $X_i$ in both applications. Part (ii) is where the size of the complementarity term becomes common. Section~\hyperref[sec:3]{3} required only a common sign. Part (iii) says that covariates move the values of the treatments and leave the distribution of resistance unchanged.

For two options $s$ and $s'$, the marginal treatment effect of moving from $s$ to $s'$ is
\begin{equation*}
\text{\normalfont MTE}_{s\to s'}(x,v)=\mathbb{E}[Y_i(s')-Y_i(s)\mid X_i=x,V_i=v].\tag{5}\label{eq:5}
\end{equation*}

With one treatment, the marginal treatment effect of Heckman and Vytlacil (\citeyear{heckman1999}) is the average effect of the treatment for participants with a given resistance to it. Here a participant has two resistances and chooses among four options, so the effect depends on both resistances and on the option she leaves and the option she enters. Averaging $\text{\normalfont MTE}_{0\to t}(x,v)$ over the resistance to the other treatment, with resistance to treatment $t$ held fixed, gives their effect for treatment $t$ offered alone.

The complementarity term enters through the participants over whom a marginal treatment effect is averaged. The values of the treatments, $\kappa$, and the distribution of resistance determine who uses both treatments, and the choice model gives the distribution of $(X_i,V_i)$ among them. What remains is the marginal treatment effect itself. Averages over other groups, such as the participants at the margin of a policy, use the same function with a different distribution of $(X_i,V_i)$.

\begin{figure}[htbp]
\centering
\renewcommand{\thefigure}{9}
\includegraphics[width=\linewidth,height=.68\textheight,keepaspectratio]{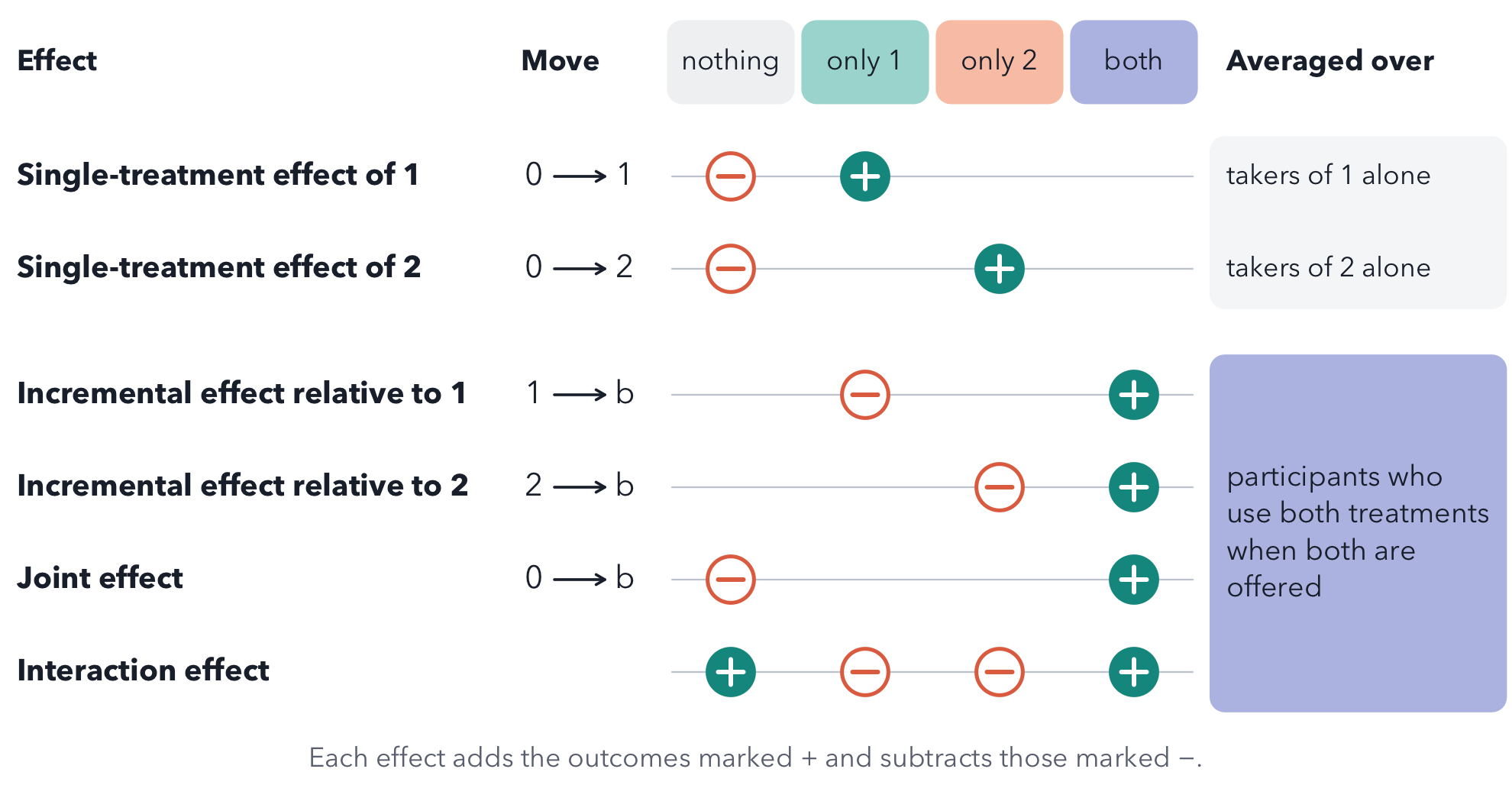}
\caption[]{\textbf{Treatment Effects.} Note: Each row is an effect. The second column gives the move that the effect describes. The effect adds the potential outcomes marked with a plus sign and subtracts those marked with a minus sign, and it is averaged over the participants named on the right. The single-treatment effect and the incremental effect have one row for each treatment.}\label{fig:9}
\end{figure}

Many effects can be written as such averages, and we introduce those that correspond to the moves that participants make. A participant can start using one treatment, add the second treatment to the first, start using both at once, or switch from one treatment to the other. The policies in Section~\hyperref[sec:4.3]{4.3} induce different combinations of these moves. We define one effect for each of the first three. The effect of a switch is the difference between the effects of the two treatments for the same participants, so it needs no separate definition. We add the interaction effect because it shows whether the gain from using both exceeds the sum of the gains from each treatment alone. It is the counterpart for outcomes of the complementarity term in choices. Figure~\hyperref[fig:9]{9} shows these four kinds of effects. Each effect is an average of marginal treatment effects over the participants it concerns.
\begin{equation*}
\begin{aligned}
\text{\normalfont single-treatment effect of }t&=\mathbb{E}[\text{\normalfont MTE}_{0\to t}(X_i,V_i)\mid M_i=\{0,t\},T_i=t],\\
\text{\normalfont incremental effect relative to }t&=\mathbb{E}[\text{\normalfont MTE}_{t\to b}(X_i,V_i)\mid M_i=\text{\normalfont full},T_i=b],\\
\text{\normalfont joint effect}&=\mathbb{E}[\text{\normalfont MTE}_{0\to b}(X_i,V_i)\mid M_i=\text{\normalfont full},T_i=b],\\
\text{\normalfont interaction effect}&=\mathbb{E}[\text{\normalfont MTE}_{0\to b}(X_i,V_i)-\text{\normalfont MTE}_{0\to1}(X_i,V_i)\\
&\qquad-\text{\normalfont MTE}_{0\to2}(X_i,V_i)\mid M_i=\text{\normalfont full},T_i=b].
\end{aligned}
\end{equation*}

The single-treatment effect compares using treatment $t$ with using nothing for the participants who take up treatment $t$ when it is offered alone. It is the local average treatment effect (LATE) of treatment $t$ (Imbens and Angrist \citeyear{imbens1994}). The other three are averages over the participants who use both treatments when both are offered. By Assumption~\hyperref[Assumption:4.1]{4.1}(i) the participants assigned the full menu who choose $b$ represent all participants who would do so, and we write the conditioning event as $M_i=\text{\normalfont full},T_i=b$. The incremental effect relative to treatment $t$ compares using both with using treatment $t$ only. The joint effect compares using both with using nothing. The interaction effect is the joint effect minus the sum of the effects that each treatment would have on its own for the same participants.

All six effects are point identified under the conditions of Section~\hyperref[sec:4.2]{4.2}, and they differ in how much they require. The single-treatment effects require no model of choice or outcomes, because each equals the difference in mean outcomes between the arms with the menus $\{0,t\}$ and $\{0\}$ divided by $p_t^{\text{\normalfont solo}}$ (Proposition~\hyperref[Proposition:B.1]{B.1}). The joint effect requires the relation between resistance and the outcome without treatment. The incremental effects and the interaction effect also require this relation for the outcome under one treatment, which is learned from covariates or from a restriction across options. We average the last three effects over the participants who use both because their mean of $Y_i(b)$ is observed. Only the means of $Y_i(1)$, $Y_i(2)$, and $Y_i(0)$ in the same group have to come from the model.

\subsection{Identification and Estimation of Marginal Treatment Effects}\label{sec:4.2}\checksec{4.2}{\thesubsection}

To identify and estimate marginal treatment effects, we add assumptions on the distribution of resistance and on mean outcomes.

\Needspace{5\baselineskip}
\renewcommand{\FixedNumber}{4.2}
\begin{fixedassumption}[Distribution of Resistance]\leavevmode\label{Assumption:4.2}\ignorespaces
The density of $V_i$ is $f_V(\cdot\,;\psi)$, where $f_V$ is known and $\psi$ is a finite-dimensional parameter. The take-up shares conditional on $X_i$ uniquely determine $\psi$, $\kappa$, $\delta_1(x)$, and $\delta_2(x)$ for every value $x$ of $X_i$.

\end{fixedassumption}

In the applications $V_i$ is bivariate normal with zero means and unit variances, and $\psi$ is the correlation $\rho$ between the two resistances. Without covariates there are four unknown parameters, $\delta_1$, $\delta_2$, $\kappa$, and $\rho$. The data provide five take-up shares, which are $p_1^{\text{\normalfont solo}}$, $p_2^{\text{\normalfont solo}}$, and three of the four shares $p_0^{\text{\normalfont full}}$, $p_1^{\text{\normalfont full}}$, $p_2^{\text{\normalfont full}}$, and $p_b^{\text{\normalfont full}}$, since these four sum to one. The two solo shares give the values of the two treatments. Given these values, the shifts reflect $\kappa$, as in Theorem~\hyperref[Theorem:3.1]{3.1}, and the level of joint take-up reflects $\rho$.

\Needspace{5\baselineskip}
\renewcommand{\FixedNumber}{4.3}
\begin{fixedassumption}[Separable Mean Outcomes]\leavevmode\label{Assumption:4.3}\ignorespaces
For $s\in\{0,1,2,b\}$,
\begin{equation*}
\mathbb{E}[Y_i(s)\mid X_i=x,V_i=v]=\phi_X(x)'\beta_s+\gamma_s'\phi_V(v),
\end{equation*}
where $\phi_X$ and $\phi_V$ are known vectors of basis functions, $\phi_X(x)$ includes a constant, and $\phi_V(V_i)$ has a finite mean.

\end{fixedassumption}

In the applications $\phi_X(x)$ consists of a constant and the covariates, and $\phi_V(v)=v$. Under Assumption~\hyperref[Assumption:4.3]{4.3} the marginal treatment effect is
\begin{equation*}
\text{\normalfont MTE}_{s\to s'}(x,v)=\phi_X(x)'(\beta_{s'}-\beta_s)+(\gamma_{s'}-\gamma_s)'\phi_V(v).\tag{6}\label{eq:6}
\end{equation*}

The first term is the part of the effect that varies with covariates, and the second is the part that varies with resistance. The two parts are additive, so the relation between the effect and resistance is the same at every covariate value. This separability is what Brinch, Mogstad, and Wiswall (\citeyear{brinch2017}) use to identify marginal treatment effects with a discrete instrument.

We consider three specifications of the slopes $\gamma_s$, from the most to the least restrictive.

\Needspace{5\baselineskip}
\renewcommand{\FixedNumber}{4.4}
\begin{fixedassumption}[Common Slopes]\leavevmode\label{Assumption:4.4}\ignorespaces
$\gamma_0=\gamma_1=\gamma_2=\gamma_b$.

\end{fixedassumption}
\Needspace{5\baselineskip}
\renewcommand{\FixedNumber}{4.5}
\begin{fixedassumption}[Selection on Gains]\leavevmode\label{Assumption:4.5}\ignorespaces
The basis is $\phi_V(v)=(\phi_{V1}(v_1)',\phi_{V2}(v_2)')'$, where $\phi_{V1}$ and $\phi_{V2}$ have the same length, and for some vectors $\gamma$ and $\xi$, $\gamma_0=\gamma$, $\gamma_1=\gamma-(\xi',0')'$, $\gamma_2=\gamma-(0',\xi')'$, and $\gamma_b=\gamma-(\xi',\xi')'$.

\end{fixedassumption}

The third specification, separate slopes, leaves the four vectors unrestricted. Kline and Walters (\citeyear{kline2016}) use this form, with coefficients on two unobserved preferences that differ across three care options. The three specifications differ in how the effect of a treatment varies with resistance. For treatment 1,
\begin{equation*}
\text{\normalfont MTE}_{0\to1}(x,v)=
\begin{cases}
\phi_X(x)'(\beta_1-\beta_0) & \text{\normalfont common slopes},\\
\phi_X(x)'(\beta_1-\beta_0)-\xi'\phi_{V1}(v_1) & \text{\normalfont selection on gains},\\
\phi_X(x)'(\beta_1-\beta_0)+(\gamma_1-\gamma_0)'\phi_V(v) & \text{\normalfont separate slopes}.
\end{cases}
\end{equation*}

Under common slopes, participants who take up a treatment readily may have better or worse outcomes than those who are reluctant, under every option alike, and at given covariates both gain the same amount from the treatment on average. Kline and Walters (\citeyear{kline2016}) describe this case as selection governed by the levels of potential outcomes, in contrast to selection based on gains. A marginal treatment effect that does not vary with resistance requires either that the effect be the same for everyone with the same covariates or that participants do not know or do not act on the differences in their effects (Mogstad and Torgovitsky \citeyear{mogstad2018}).

Under selection on gains, the effect of using treatment $t$ varies only with resistance to that treatment. When $\phi_V(v)=v$, it falls by $\xi$ for each unit of resistance. With $\xi>0$ in this case, participants with low resistance to a treatment have larger effects, which are larger gains when a higher outcome is better. The parameter $\xi$ is the same for both treatments, and the interaction effect does not vary with resistance. Several studies find evidence that people who take up a treatment readily gain a different amount from it than people who are reluctant (Carneiro, Heckman, and Vytlacil \citeyear{carneiro2011}; Kline and Walters \citeyear{kline2016}). We therefore report estimates under selection on gains next to those under common slopes, and Appendix~\hyperref[sec:C.1]{C.1} gives estimates under separate slopes.

Let $\lambda_{M,s}(x)=\mathbb{E}[\phi_V(V_i)\mid X_i=x,M_i=M,T_i=s]$ be the mean of $\phi_V(V_i)$ among the participants with covariates $x$ who choose $s$ from menu $M$. It is known once the choice model is known. Under the assumptions above, the observed mean outcomes satisfy
\begin{equation*}
\mathbb{E}[Y_i\mid X_i=x,M_i=M,T_i=s]=\phi_X(x)'\beta_s+\gamma_s'\lambda_{M,s}(x).\tag{7}\label{eq:7}
\end{equation*}

This is a linear regression of the outcome on $\phi_X(x)$ and $\lambda_{M,s}(x)$.

\Needspace{5\baselineskip}
\renewcommand{\FixedNumber}{4.6}
\begin{fixedtheorem}[Point Identification of Marginal Treatment Effects]\leavevmode\label{Theorem:4.6}\ignorespaces
Suppose Assumptions~\hyperref[Assumption:2.2]{2.2} and \hyperref[Assumption:4.1]{4.1} through \hyperref[Assumption:4.3]{4.3} hold with one of the three specifications of the slopes, and the potential outcomes are integrable. If the regressors in equation~(\hyperref[eq:7]{7}), with the restrictions of the specification imposed, are not collinear, then $\beta_s$ and $\gamma_s$ are identified for every $s$, and so are the marginal treatment effects and the effects of Section~\hyperref[sec:4.1]{4.1}.

\end{fixedtheorem}

Once the marginal treatment effects are identified, many effects of interest can be estimated as averages of them. The next subsection introduces the estimands that address the second policy question.

\subsection{Identification and Estimation of Marginal Policy-Relevant Treatment Effects}\label{sec:4.3}\checksec{4.3}{\thesubsection}

The second policy question is how to encourage use. A policymaker who wants to improve outcomes can subsidize treatment 1, treatment 2, or the use of the two together, and needs to know which subsidy does the most for the people who respond to it. In the model, a subsidy for treatment $t$ raises its value $\delta_t$, and a subsidy for joint use raises the complementarity term $\kappa$. Each subsidy changes the choices of different participants. To compare the three, we therefore need the average effect of each on the participants whose choices it changes. Let $T_i^0$ and $T_i'$ denote participant $i$'s choices before and after a policy.

\Needspace{5\baselineskip}
\renewcommand{\FixedNumber}{4.7}
\begin{fixedassumption}[Policy Invariance]\leavevmode\label{Assumption:4.7}\ignorespaces
The policy changes only the menu and the values of $\delta_1$, $\delta_2$, and $\kappa$. It leaves $(X_i,\allowbreak V_i,\allowbreak Y_i(0),\allowbreak Y_i(1),\allowbreak Y_i(2),\allowbreak Y_i(b))$ unchanged, and participants choose according to the utilities in equation~(\hyperref[eq:1]{1}) with the new values.

\end{fixedassumption}

For a policy that changes the choices of a positive share of participants, the policy-relevant treatment effect (PRTE) is the average effect on those participants (Heckman and Vytlacil \citeyear{heckman2001}, \citeyear{heckman2005}),
\begin{equation*}
\text{\normalfont PRTE}=\mathbb{E}[Y_i(T_i')-Y_i(T_i^0)\mid T_i'\ne T_i^0]
=\frac{\mathbb{E}[Y_i(T_i')]-\mathbb{E}[Y_i(T_i^0)]}{\mathbb{P}(T_i'\ne T_i^0)}.\tag{8}\label{eq:8}
\end{equation*}

The denominator counts everyone whose choice changes, including those who switch treatments. Given the choice model and a policy that changes the menu or the values of $\delta_1(x)$, $\delta_2(x)$, and $\kappa$, the PRTE averages marginal treatment effects (MTEs) over the participants who make each move and is identified when the MTEs are.

Write $T_i(\delta_1,\delta_2,\kappa)$ for the choice from the full menu, where $\delta_t$ stands for $\delta_t(X_i)$. We keep this menu fixed and raise one parameter at a time from the values at which $T_i^0=T_i(\delta_1,\delta_2,\kappa)$. Following Carneiro, Heckman, and Vytlacil (\citeyear{carneiro2010}, \citeyear{carneiro2011}), we define the marginal policy-relevant treatment effects (MPRTEs) as the limits
\begin{equation*}
\begin{aligned}
\text{\normalfont MPRTE}_{\delta_1}&=\lim_{h\downarrow0}\mathbb{E}\bigl[Y_i(T_i(\delta_1+h,\delta_2,\kappa))-Y_i(T_i^0)\mid T_i(\delta_1+h,\delta_2,\kappa)\ne T_i^0\bigr],\\
\text{\normalfont MPRTE}_{\delta_2}&=\lim_{h\downarrow0}\mathbb{E}\bigl[Y_i(T_i(\delta_1,\delta_2+h,\kappa))-Y_i(T_i^0)\mid T_i(\delta_1,\delta_2+h,\kappa)\ne T_i^0\bigr],\\
\text{\normalfont MPRTE}_{\kappa}&=\lim_{h\downarrow0}\mathbb{E}\bigl[Y_i(T_i(\delta_1,\delta_2,\kappa+h))-Y_i(T_i^0)\mid T_i(\delta_1,\delta_2,\kappa+h)\ne T_i^0\bigr].
\end{aligned}\tag{9}\label{eq:9}
\end{equation*}

\Needspace{5\baselineskip}
\renewcommand{\FixedNumber}{4.8}
\begin{fixedtheorem}[Identification of Marginal Policy-Relevant Treatment Effects]\leavevmode\label{Theorem:4.8}\ignorespaces
Suppose that exclusion and no interference (Assumption~\hyperref[Assumption:2.2]{2.2}), the choice model (Assumptions~\hyperref[Assumption:4.1]{4.1} and \hyperref[Assumption:4.2]{4.2}), and policy invariance (Assumption~\hyperref[Assumption:4.7]{4.7}) hold. Let the menu be full, the potential outcomes be integrable, and the regularity conditions in Appendix~\hyperref[sec:A.7]{A.7} hold. Then
\begin{equation*}
\begin{aligned}
\text{\normalfont MPRTE}_{\delta_t}&=\dfrac{\partial\,\mathbb{E}[Y_i(T_i(\delta_1,\delta_2,\kappa))]/\partial\delta_t}{\partial\,\mathbb{P}(T_i(\delta_1,\delta_2,\kappa)\in\{t,b\})/\partial\delta_t}\quad(t=1,2),\\[6pt]
\text{\normalfont MPRTE}_{\kappa}&=\dfrac{\partial\,\mathbb{E}[Y_i(T_i(\delta_1,\delta_2,\kappa))]/\partial\kappa}{\partial\,\mathbb{P}(T_i(\delta_1,\delta_2,\kappa)=b)/\partial\kappa},
\end{aligned}\tag{10}\label{eq:10}
\end{equation*}
where the derivatives are right derivatives and $\delta_t(x)$ rises by the same amount at every $x$. If the conditions of Theorem~\hyperref[Theorem:4.6]{4.6} also hold, the MPRTEs are identified.

\end{fixedtheorem}

\begin{figure}[htbp]
\centering
\renewcommand{\thefigure}{10}
\includegraphics[width=\linewidth,height=.68\textheight,keepaspectratio]{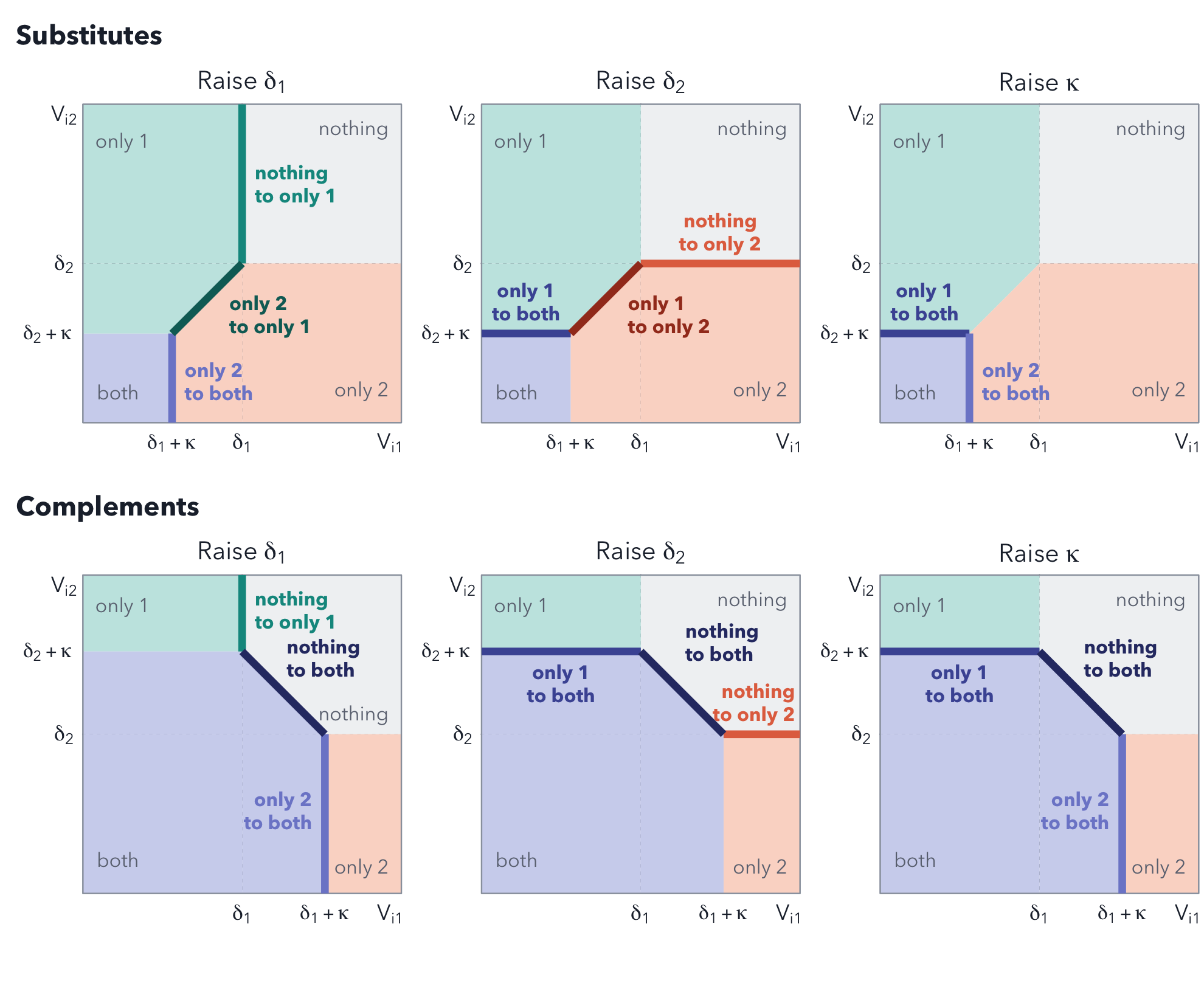}
\caption[]{\textbf{Participants at the Margin of Each Policy.} Note: Each panel is the plane of resistance to treatment 1 (horizontal) and to treatment 2 (vertical) under the full menu. The top row shows substitutes and the bottom row complements. Thick lines are the boundaries at which a small increase in $\delta_1$, $\delta_2$, or $\kappa$ changes choices, labeled with the option participants leave and the option they move to. The MPRTE averages the marginal treatment effect along these lines.}\label{fig:10}
\end{figure}

The numerator is the derivative of the mean outcome, and the denominator is the derivative of the share of participants who use the treatment that became more attractive, or who use both treatments when $\kappa$ rises. The rise in this share counts everyone whose choice changes, because each of them moves into those options. Both derivatives are integrals along the boundaries in Figure~\hyperref[fig:10]{10}. For complements ($\kappa\ge0$), the numerator of $\text{\normalfont MPRTE}_{\kappa}$ is
\begin{equation*}
\begin{aligned}
\mathbb{E}\Bigl[&\int_{-\infty}^{\delta_1}\text{\normalfont MTE}_{1\to b}(X_i,(v_1,\delta_2+\kappa))\,f_V(v_1,\delta_2+\kappa;\psi)\,dv_1\\
&+\int_{-\infty}^{\delta_2}\text{\normalfont MTE}_{2\to b}(X_i,(\delta_1+\kappa,v_2))\,f_V(\delta_1+\kappa,v_2;\psi)\,dv_2\\
&+\int_{\delta_2}^{\delta_2+\kappa}\text{\normalfont MTE}_{0\to b}(X_i,(\delta_1+\delta_2+\kappa-v_2,v_2))\,f_V(\delta_1+\delta_2+\kappa-v_2,v_2;\psi)\,dv_2\Bigr].
\end{aligned}\tag{11}\label{eq:11}
\end{equation*}

The three integrals are over the participants who add treatment 2 to treatment 1, those who add treatment 1 to treatment 2, and those who start using both at once. The denominator has the same form with each MTE replaced by one. Appendix~\hyperref[sec:A.7]{A.7} gives the formulas for substitutes and for the other two policies.

The MPRTE is thus an average of marginal treatment effects, taken over the participants at the margin of the policy. Figure~\hyperref[fig:10]{10} shows where they are. Along each thick line two options tie for the highest utility, and a small increase in the parameter moves the participants close to the line from one option to the other. The lines and the moves along them differ across the three policies, so the three MPRTEs can differ.

\section{Empirical Application 1: Mental Health Care and Livelihoods Assistance in India}\label{sec:5}\checksec{5}{\thesection}

This section applies the results to the experiment of Angelucci and Bennett (\citeyear{angelucci2024}) in India. Section~\hyperref[sec:5.1]{5.1} describes the experiment and the data. Section~\hyperref[sec:5.2]{5.2} studies take-up and complementarity. Section~\hyperref[sec:5.3]{5.3} reports the treatment effects. Section~\hyperref[sec:5.4]{5.4} reports the marginal policy-relevant treatment effects.

\subsection{Experiment and Data}\label{sec:5.1}\checksec{5.1}{\thesubsection}

Angelucci and Bennett (\citeyear{angelucci2024}) studied 1,000 adults with mild to moderate symptoms of depression in India. Treatment 1 was free psychiatric care for eight months, with monthly consultations, medication, and transport to the hospital. Treatment 2 was livelihoods assistance, in which participants attended two three-hour group meetings and could then receive individual help such as job placement or small loans. The 1,000 adults lived in 506 villages and wards, and all participants in the same village or ward received the same offer. The researchers first divided the villages and wards into nine strata, one for each combination of three regions and three terciles of village wealth, and then randomly assigned them to four arms within each stratum. Of the 1,000 adults, 395 were offered nothing, 207 were offered psychiatric care alone, 205 were offered livelihoods assistance alone, and 193 were offered both at the same time. The outcome is the PHQ-9 score, which ranges from 0 to 27. A fall in the score means that symptoms have improved. We estimate effects separately for each survey round. Rounds 2 and 3 took place during the period of care (4 and 8 months after recruitment) and rounds 4 and 5 after care ended (16 and 26 months). The covariates $X_i$ describe the region and the wealth tercile of the participant's village or ward. They consist of indicators for two of the three regions and two of the three terciles, with the remaining region and tercile as the reference categories.

We compute take-up shares and mean scores within each of the nine strata and weight each stratum by its share of the 1,000 adults. When a participant's score is missing in a survey round, we use the distribution of scores among respondents in the same stratum and arm who made the same choice. If there is no such respondent, we use respondents from all strata in the same arm who made the same choice (two participants in round 4 and four in round 5). All confidence intervals in Section~\hyperref[sec:5]{5} are 95 percent percentile intervals from 1,000 bootstrap samples. Because offers were assigned by village or ward, each bootstrap sample redraws whole villages and wards with replacement within each stratum and arm. We use the bivariate normal distribution of resistance and the linear specification of mean outcomes in Section~\hyperref[sec:4.2]{4.2}.

\subsection{Take-Up and Complementarity}\label{sec:5.2}\checksec{5.2}{\thesubsection}

\begin{figure}[htbp]
\centering
\renewcommand{\thefigure}{11}
\includegraphics[width=\linewidth,height=.68\textheight,keepaspectratio]{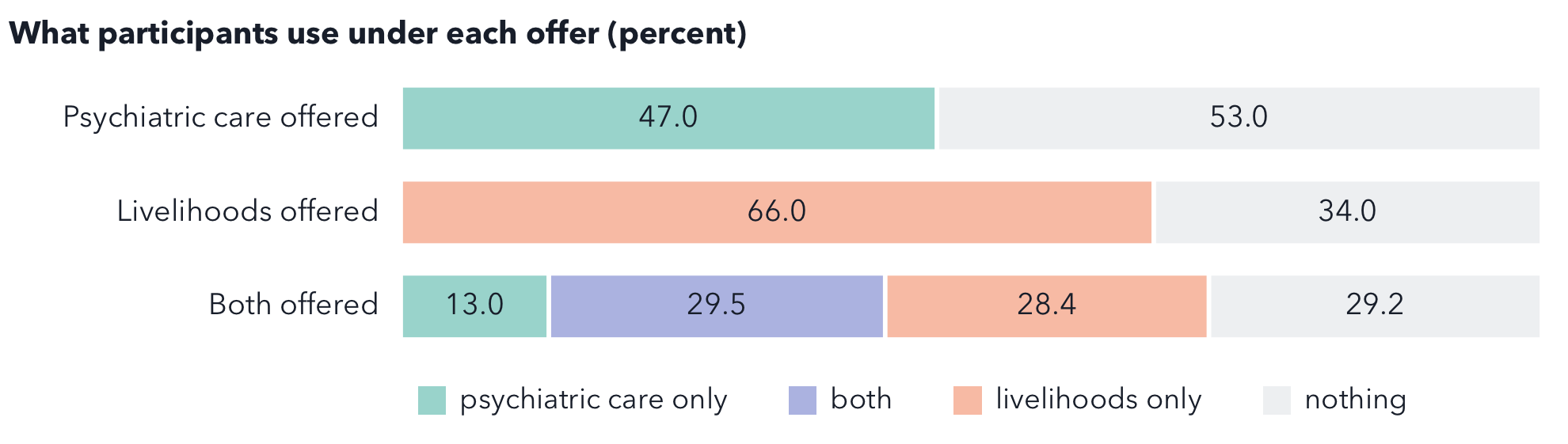}
\caption[]{\textbf{Take-Up in India.} Note: Share of participants choosing each option in the three arms that offer a treatment, in percent. Table~\hyperref[tab:1]{1} gives the 95 percent intervals.}\label{fig:11}
\end{figure}

Participants were more likely to take up livelihoods assistance than psychiatric care when each was offered alone (66.0 against 47.0 percent). When both were offered, about as many participants used both as used neither or used livelihoods assistance alone (Figure~\hyperref[fig:11]{11} and Table~\hyperref[tab:1]{1}). Only 13.0 percent used care alone. Offering the other treatment reduced estimated take-up more for livelihoods assistance than for psychiatric care (8.2 against 4.5 percentage points). Under the common sign in Assumption~\hyperref[Assumption:2.5]{2.5}, both estimates point to substitutes by Theorem~\hyperref[Theorem:3.1]{3.1}. Both 95 percent intervals contain zero, so the experiment leaves the sign uncertain. If the sign may vary across participants, the estimated range for joint take-up due to complementarity still lies entirely below zero ($-17.5$ to $-12.7$ points, Proposition~\hyperref[Proposition:B.2]{B.2}).

Taking the estimates at face value, substitution reduces joint use by almost a third. By Theorem~\hyperref[Theorem:3.2]{3.2}, the share who would take up each treatment on its own is 42.2 percent (with a 95 percent interval of 30.4 to 54.3). The share using both falls short of this by 12.7 points, and the interval for the difference includes zero ($-29.3$ to 3.8). Many participants would thus accept each offer alone, but some of them choose just one treatment when offered both.

What would the program lose by offering less? More participants would stop using any treatment if the program withdrew livelihoods assistance than if it withdrew care (23.9 against 4.8 percent of all participants, with only the first interval excluding zero). Since the estimates point to substitutes, some participants would turn to care once livelihoods assistance was withdrawn, and the take-up of care would rise (from 42.5 to 47.0 percent at the point estimates, an increase whose interval includes zero). Yet most of those who use only livelihoods assistance would decline care offered alone. These participants are about a third of all who use a treatment under the full menu. If both remained available but each participant could use only one, the estimates imply that nobody would stop (Corollary~\hyperref[Corollary:3.4]{3.4} under Assumption~\hyperref[Assumption:3.3]{3.3}).

\begin{table}[htbp]
\centering
\renewcommand{\thetable}{1}
\caption[]{\textbf{Take-Up and Complementarity in India.}}\label{tab:1}
\small\renewcommand{\arraystretch}{1.08}\setlength{\tabcolsep}{4pt}
\begin{tabular*}{\linewidth}{@{}l@{\extracolsep{\fill}}cc@{}}
\toprule
 & Estimate & 95 percent interval \\
\midrule
\multicolumn{3}{@{}l}{\emph{Take-up when one treatment is offered}} \\[1pt]
\hspace{1em}Psychiatric care, $p_1^{\text{\normalfont solo}}$ & 47.0 & [41.3, 53.8] \\
\hspace{1em}Livelihoods assistance, $p_2^{\text{\normalfont solo}}$ & 66.0 & [58.5, 72.9] \\
\addlinespace[5pt]
\multicolumn{3}{@{}l}{\emph{Choices when both are offered}} \\[1pt]
\hspace{1em}Neither, $p_0^{\text{\normalfont full}}$ & 29.2 & [22.1, 36.5] \\
\hspace{1em}Psychiatric care only, $p_1^{\text{\normalfont full}}$ & 13.0 & [9.0, 17.9] \\
\hspace{1em}Livelihoods assistance only, $p_2^{\text{\normalfont full}}$ & 28.4 & [22.0, 34.8] \\
\hspace{1em}Both, $p_b^{\text{\normalfont full}}$ & 29.5 & [22.5, 36.9] \\
\addlinespace[5pt]
\multicolumn{3}{@{}l}{\emph{Change in take-up when the other treatment is offered}} \\[1pt]
\hspace{1em}Psychiatric care, $p_1^{\text{\normalfont shift}}$ & $-4.5$ & [$-14.8$, 5.3] \\
\hspace{1em}Livelihoods assistance, $p_2^{\text{\normalfont shift}}$ & $-8.2$ & [$-18.6$, 3.0] \\
\addlinespace[5pt]
\multicolumn{3}{@{}l}{\emph{Joint take-up due to complementarity, $p_b^{\text{\normalfont full}}-p_b^{\text{\normalfont solo}}$}} \\[1pt]
\hspace{1em}Common sign & $-12.7$ & [$-29.3$, 3.8] \\
\hspace{1em}Sign may differ & $-17.5$ to $-12.7$ & [$-27.3$, 3.8] \\
\addlinespace[5pt]
\multicolumn{3}{@{}l}{\emph{Participants who stop using any treatment}} \\[1pt]
\hspace{1em}Livelihoods assistance withdrawn & 23.9 & [13.6, 33.1] \\
\hspace{1em}Psychiatric care withdrawn & 4.8 & [$-4.9$, 15.4] \\
\hspace{1em}One treatment per person, common sign & 0.0 & [0.0, 0.0] \\
\bottomrule
\end{tabular*}
\par\vspace{4pt}\begin{minipage}{\linewidth}\setstretch{1}\footnotesize Note: Percent of all participants. Changes and differences are in percentage points. A range gives the smallest and largest values consistent with the estimated take-up shares. The last row is zero in every bootstrap sample because the sign is held at substitutes.\end{minipage}
\end{table}

\subsection{Treatment Effects}\label{sec:5.3}\checksec{5.3}{\thesubsection}

We begin with effects that do not require the choice model. Dividing the difference in mean scores between an arm that offers treatment and the arm offered nothing by the share who use a treatment in the first arm gives a local average treatment effect (LATE), the average effect on the participants who use something when it is offered (Imbens and Angrist \citeyear{imbens1994}). The LATE of offering both treatments is a reduction in symptoms that is largest at 16 months, eight months after care ended (2.62 points, Table~\hyperref[tab:2]{2}). Its interval excludes zero at 4, 8, and 16 months and includes zero at 26 months. The LATEs of offering one treatment are smaller in the first three rounds, and all eight intervals include zero. The evidence of an improvement is thus clearer for the combined offer than for either treatment alone. The LATE of the combined offer averages over participants who use one treatment and those who use both, and the choice model separates them.

\begin{figure}[htbp]
\centering
\renewcommand{\thefigure}{12}
\includegraphics[width=\linewidth,height=.68\textheight,keepaspectratio]{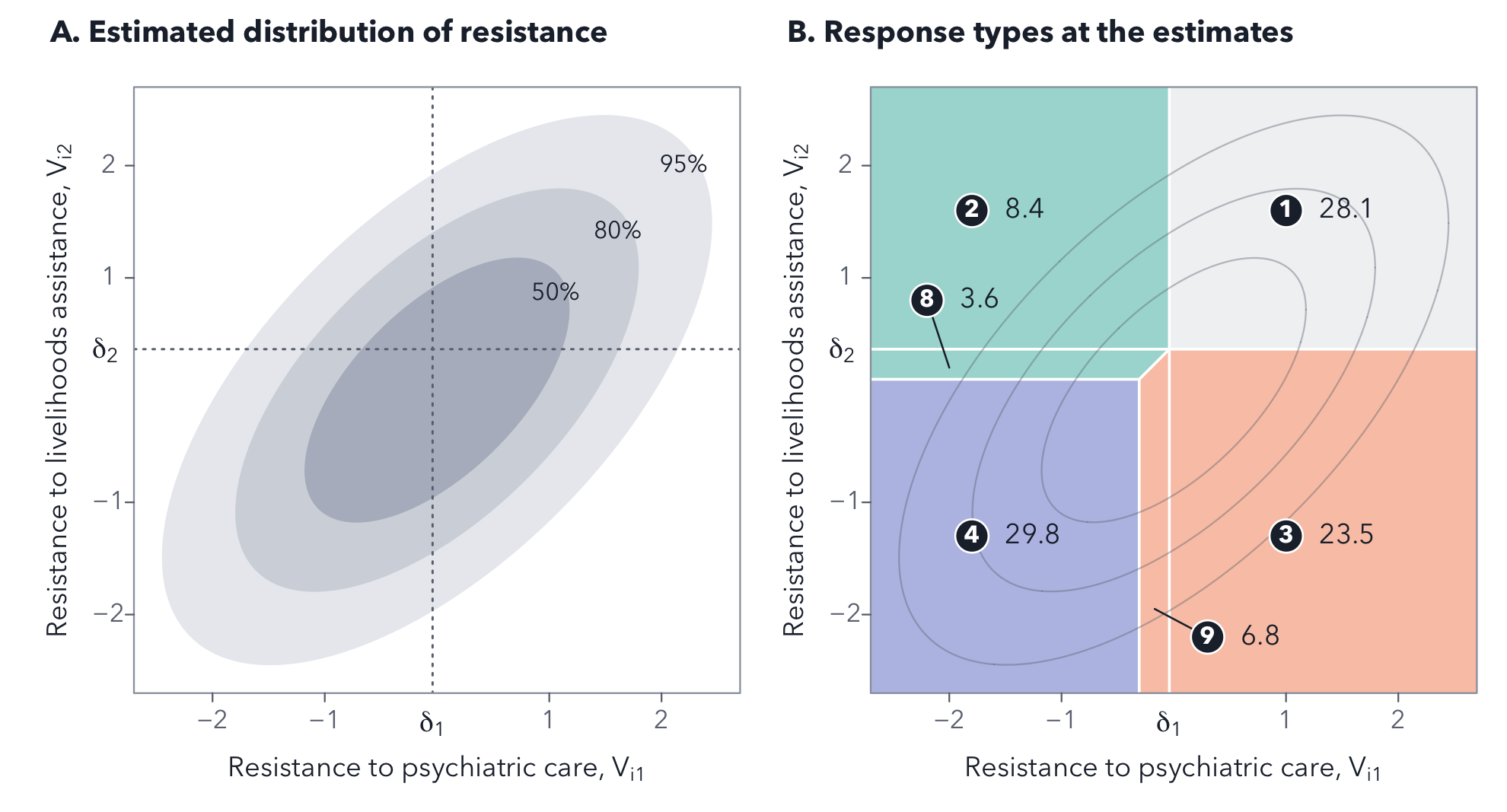}
\caption[]{\textbf{Estimated Choice Model in India.} Note: The axes are the resistance to each treatment, and $\delta_1$ and $\delta_2$ mark the averages of $\delta_1(X_i)$ and $\delta_2(X_i)$ across participants. Panel A: the estimated bivariate normal distribution. The shaded areas contain 50, 80, and 95 percent of participants. Panel B: the response types of Figure~\hyperref[fig:4]{4} at the estimated values, colored by the choice when both are offered, with the curves of panel A. The number beside each type is its share in percent implied by the choice model and averaged over the covariates. It can differ from the share that Lemma~\hyperref[Lemma:2.6]{2.6} gives for the take-up shares in Table~\hyperref[tab:1]{1}.}\label{fig:12}
\end{figure}

We next estimate the choice model, which describes who uses both treatments (Figure~\hyperref[fig:12]{12}). The estimated correlation between the two resistances is positive (0.61, with a 95 percent interval of 0.21 to 0.87), so participants who are reluctant to use one treatment tend to be reluctant to use the other. The estimated complementarity term is negative, but its interval includes zero ($\kappa=-0.27$, with an interval of $-0.63$ to 0.10). At these estimates, about a tenth of participants would use each treatment offered alone but only one of them when both are offered (types 8 and 9). Most participants who would use each treatment on its own thus use both (type 4).

Table~\hyperref[tab:3]{3} reports effects on the participants who use both treatments, under common slopes and under selection on gains. Using both rather than neither lowers the score in every round. In the first three rounds the reduction under common slopes is about a fifth to a quarter of the initial score in the arm offered nothing (2.69 to 3.77 points), and the intervals exclude zero under both specifications. Adding either treatment to the other also lowers the estimated score in every round, although many of these intervals include zero. The interval for the interaction effect includes zero in every round. Adding eight more baseline variables to the covariates, including age, gender, and the initial PHQ-9 score, has little effect on the estimates under common slopes (a reduction of 2.36 to 3.49 points from using both rather than neither in the first three rounds). Using both treatments therefore improves symptoms for more than a year, and we find no clear evidence that the two treatments strengthen or weaken each other's effects.

\begin{table}[htbp]
\centering
\renewcommand{\thetable}{2}
\caption[]{\textbf{Local Average Treatment Effects on Symptoms in India.}}\label{tab:2}
\small\renewcommand{\arraystretch}{1.08}\setlength{\tabcolsep}{4pt}
\begin{tabular*}{\linewidth}{@{}l@{\extracolsep{\fill}}cccc@{}}
\toprule
Offer & 4 months & 8 months & 16 months & 26 months \\
\midrule
\hspace{1em}Psychiatric care alone & $-1.59$ & $-1.83$ & $-1.25$ & 0.29 \\
 & [$-3.46$, 0.27] & [$-3.90$, 0.14] & [$-3.24$, 0.92] & [$-1.72$, 2.15] \\[2pt]
\hspace{1em}Livelihoods assistance alone & $-0.98$ & $-0.77$ & $-1.17$ & 0.45 \\
 & [$-2.32$, 0.37] & [$-2.09$, 0.41] & [$-2.52$, 0.12] & [$-0.84$, 1.86] \\[2pt]
\hspace{1em}Both & $-1.65$ & $-2.31$ & $-2.62$ & $-1.11$ \\
 & [$-2.92$, $-0.15$] & [$-3.60$, $-1.08$] & [$-4.05$, $-1.26$] & [$-2.44$, 0.17] \\
\bottomrule
\end{tabular*}
\par\vspace{4pt}\begin{minipage}{\linewidth}\setstretch{1}\footnotesize Note: PHQ-9 points. Each LATE compares the arm with the arm offered nothing. Negative values are improvements, and columns give the time since recruitment. Brackets contain 95 percent intervals.\end{minipage}
\end{table}

\begin{table}[htbp]
\centering
\renewcommand{\thetable}{3}
\caption[]{\textbf{Effects on Participants Who Use Both Treatments in India.}}\label{tab:3}
\small\renewcommand{\arraystretch}{1.08}\setlength{\tabcolsep}{4pt}
\begin{tabular*}{\linewidth}{@{}l@{\extracolsep{\fill}}cccc@{}}
\toprule
 & 4 months & 8 months & 16 months & 26 months \\
\midrule
\multicolumn{5}{@{}l}{\emph{Common slopes}} \\[1pt]
\hspace{1em}Both rather than neither & $-2.69$ & $-3.28$ & $-3.77$ & $-2.04$ \\
 & [$-4.69$, $-0.45$] & [$-5.06$, $-1.62$] & [$-6.02$, $-1.50$] & [$-3.99$, $-0.04$] \\[2pt]
\hspace{1em}Adding livelihoods assistance to care & $-1.17$ & $-1.58$ & $-2.31$ & $-1.45$ \\
 & [$-2.82$, 0.72] & [$-3.47$, 0.17] & [$-4.39$, $-0.08$] & [$-2.97$, 0.34] \\[2pt]
\hspace{1em}Adding care to livelihoods assistance & $-1.89$ & $-2.22$ & $-2.12$ & $-1.83$ \\
 & [$-3.94$, $-0.005$] & [$-4.09$, $-0.50$] & [$-4.27$, 0.04] & [$-3.68$, 0.12] \\[2pt]
\hspace{1em}Interaction effect & $-0.38$ & $-0.52$ & $-0.66$ & $-1.24$ \\
 & [$-2.21$, 1.45] & [$-2.37$, 1.28] & [$-2.87$, 1.36] & [$-3.03$, 0.66] \\[2pt]
\addlinespace[5pt]
\multicolumn{5}{@{}l}{\emph{Selection on gains}} \\[1pt]
\hspace{1em}Both rather than neither & $-3.00$ & $-3.26$ & $-3.19$ & $-1.63$ \\
 & [$-5.07$, $-0.75$] & [$-5.40$, $-1.47$] & [$-5.52$, $-1.01$] & [$-3.48$, 0.15] \\[2pt]
\hspace{1em}Adding livelihoods assistance to care & $-0.55$ & $-1.63$ & $-3.45$ & $-2.26$ \\
 & [$-2.96$, 1.90] & [$-4.47$, 0.85] & [$-6.53$, $-0.45$] & [$-4.92$, 0.53] \\[2pt]
\hspace{1em}Adding care to livelihoods assistance & $-1.12$ & $-2.27$ & $-3.55$ & $-2.84$ \\
 & [$-4.04$, 1.57] & [$-4.72$, 0.22] & [$-6.87$, $-0.42$] & [$-6.07$, 0.32] \\[2pt]
\hspace{1em}Interaction effect & 1.33 & $-0.64$ & $-3.81$ & $-3.47$ \\
 & [$-3.12$, 6.06] & [$-5.51$, 3.96] & [$-9.53$, 1.00] & [$-9.16$, 1.65] \\
\bottomrule
\end{tabular*}
\par\vspace{4pt}\begin{minipage}{\linewidth}\setstretch{1}\footnotesize Note: PHQ-9 points. Negative values are improvements, and columns give the time since recruitment. Brackets contain 95 percent intervals.\end{minipage}
\end{table}

\subsection{MPRTE}\label{sec:5.4}\checksec{5.4}{\thesubsection}

The second policy question compares three subsidies. In the choice model, a subsidy for psychiatric care raises $\delta_1$, a subsidy for livelihoods assistance raises $\delta_2$, and a subsidy for joint use raises $\kappa$. Care was already free in the experiment, so a subsidy here stands for a payment or service that makes use more attractive without affecting outcomes in any other way. For a small increase in each parameter, we estimate which participants change their choices and the average effect on them, which is the MPRTE.

\begin{figure}[htbp]
\centering
\renewcommand{\thefigure}{13}
\includegraphics[width=\linewidth,height=.68\textheight,keepaspectratio]{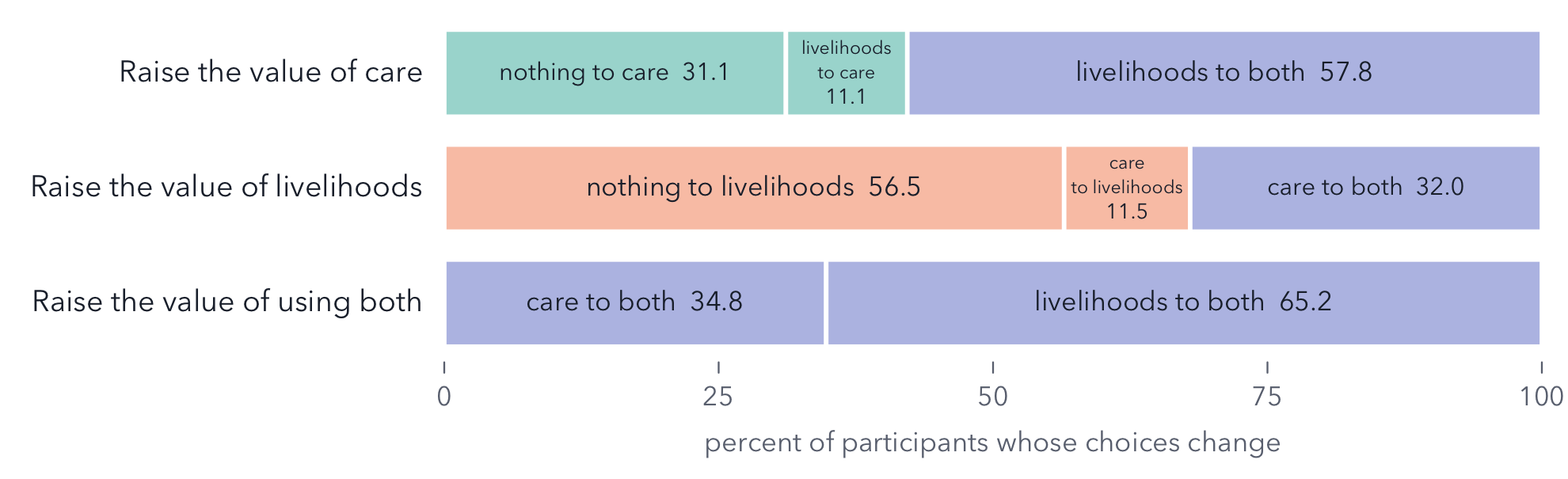}
\caption[]{\textbf{Participants at the Margin of Each Policy in India.} Note: Composition of the participants whose choices change after a small increase in $\delta_1$, $\delta_2$, or $\kappa$, in percent. Colors show the option that participants move to. Care is psychiatric care.}\label{fig:13}
\end{figure}

The three subsidies reach different participants (Figure~\hyperref[fig:13]{13}). Making psychiatric care more attractive mainly leads participants who already use livelihoods assistance to add care (57.8 percent of those who respond). Making livelihoods assistance more attractive mainly draws in participants who use neither treatment (56.5 percent). Under the negative estimate of $\kappa$, each of these subsidies also leads some participants to switch from the other treatment (11.1 and 11.5 percent), although the intervals for both shares extend down to zero (Table~\hyperref[tab:C.2]{C.2}). At the point estimates, a subsidy for joint use reaches only participants who already use one treatment, and almost twice as many add care as add livelihoods assistance (65.2 against 34.8 percent). Its effect therefore depends on what participants gain from a second treatment.

\begin{figure}[htbp]
\centering
\renewcommand{\thefigure}{14}
\includegraphics[width=\linewidth,height=.68\textheight,keepaspectratio]{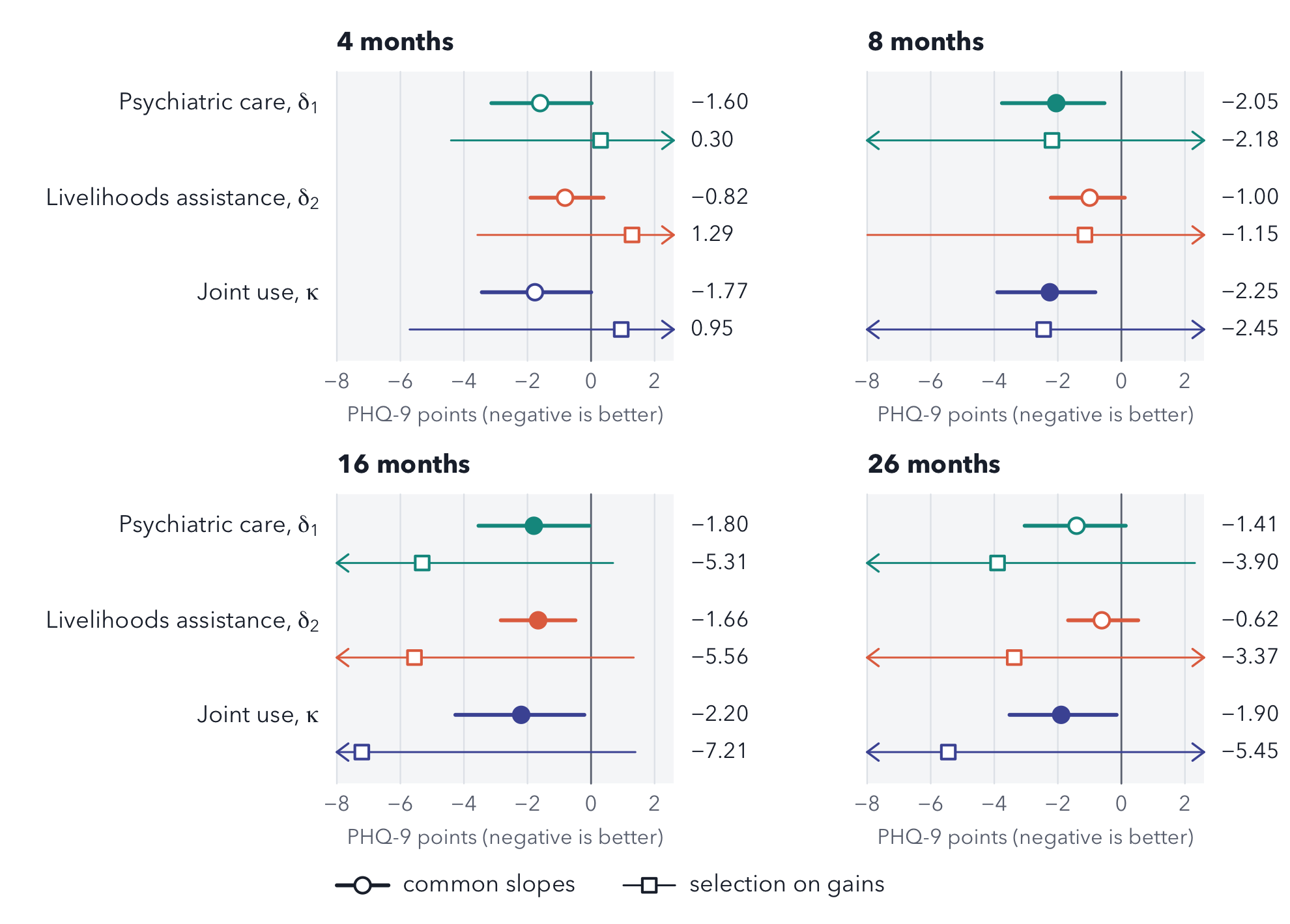}
\caption[]{\textbf{Marginal Policy-Relevant Treatment Effects in India.} Note: Average effects for participants at the margin of each policy, with one panel for each survey round. Colors show the parameter that rises. Circles are estimates under common slopes and squares those under selection on gains. The numbers on the right give the point estimates in PHQ-9 points, and negative values indicate improvement. Lines show 95 percent intervals, and arrows mark intervals that extend beyond the axis. A filled marker means that the interval excludes zero.}\label{fig:14}
\end{figure}

Under common slopes, the subsidy for joint use yields the largest estimated improvement in every round and the subsidy for livelihoods assistance the smallest (Figure~\hyperref[fig:14]{14} and Table~\hyperref[tab:C.3]{C.3}). The interval for joint use excludes zero at 8, 16, and 26 months, that for care at 8 and 16 months, and that for livelihoods assistance only at 16 months. Under selection on gains all twelve intervals include zero, and the point estimates are positive at 4 months. The evidence of an improvement among participants at the margin thus rests on common slopes. Given this specification, a subsidy for joint use is the policy with the strongest evidence of reducing symptoms of depression among the participants who respond to it.

These results also bear on whether to withdraw a treatment. In every round livelihoods assistance has the less favorable point estimate when it is offered alone (all intervals include zero), and under common slopes a subsidy for it has the smallest estimated effect of the three. It might therefore look like the treatment to drop. Its withdrawal, however, would leave more participants without any treatment than the withdrawal of care (Section~\hyperref[sec:5.2]{5.2}), and under common slopes adding it to care lowers symptoms at 16 months. Its effect when offered alone could thus understate what it contributes to the program.

\section{Empirical Application 2: Wage Subsidies and Training in Jordan}\label{sec:6}\checksec{6}{\thesection}

This section applies the results to the experiment of Groh et al.\ (\citeyear{groh2016}) in Jordan. Section~\hyperref[sec:6.1]{6.1} describes the experiment and the data. Section~\hyperref[sec:6.2]{6.2} studies take-up and complementarity. Section~\hyperref[sec:6.3]{6.3} reports the effects on employment.

\subsection{Experiment and Data}\label{sec:6.1}\checksec{6.1}{\thesubsection}

The Jordan New Opportunities for Women experiment of Groh et al.\ (\citeyear{groh2016}) offered wage subsidies and training to women who graduated from eight public community colleges in 2010. Treatment 1 was a voucher that paid an employer who hired the holder the equivalent of the minimum wage for up to six months. Treatment 2 was a free 45-hour course on communication, teamwork, and job search. A lottery within 16 strata assigned the 1,347 women to four arms. We count a woman as taking up training if she completed the course and the subsidy if her voucher was used. A woman could use the voucher only if she found an employer willing to hire her. Some women who did not use it may therefore have wanted to but found no such employer, and resistance to the subsidy includes this difficulty.

As in Section~\hyperref[sec:5.1]{5.1}, we combine estimates across strata using their full sample shares. We impute missing outcomes from respondents in the same arm who made the same choice and belong to the same stratum or, for the MPRTEs, graduated from the same community college. We use the same bivariate normal model of resistance. The covariates $X_i$ define the strata and indicate whether the woman attended college in the capital region, scored above the median on the secondary-school exam, planned to work full time and thought she was at least somewhat likely to have a job within six months of graduating, and was allowed to go to the market alone. All confidence intervals in Section~\hyperref[sec:6]{6} are 95 percent percentile intervals from 1,000 bootstrap samples. Because offers were assigned to individual women, each bootstrap sample redraws women with replacement within each stratum and arm.

\subsection{Take-Up and Complementarity}\label{sec:6.2}\checksec{6.2}{\thesubsection}

\begin{figure}[htbp]
\centering
\renewcommand{\thefigure}{15}
\includegraphics[width=\linewidth,height=.68\textheight,keepaspectratio]{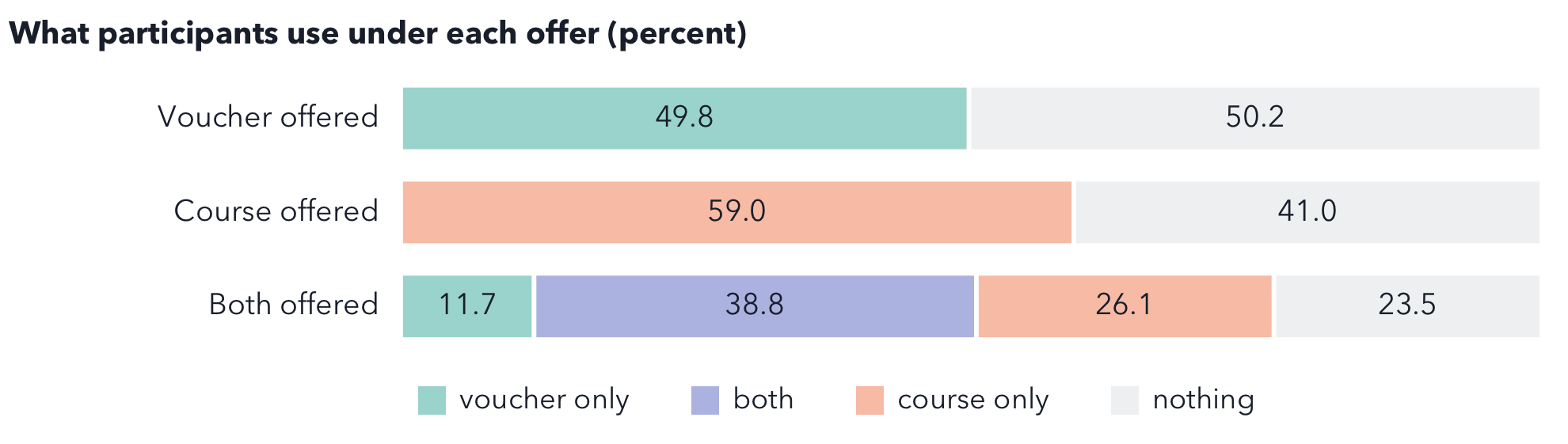}
\caption[]{\textbf{Take-Up in Jordan.} Note: Share of women choosing each option in the three arms that offer a treatment, in percent. Table~\hyperref[tab:4]{4} gives the 95 percent intervals.}\label{fig:15}
\end{figure}

Offered alone, the course attracted more women than the voucher (59.0 against 49.8 percent). When both were offered, more women used both than chose any other option (38.8 percent, Figure~\hyperref[fig:15]{15} and Table~\hyperref[tab:4]{4}). Offering the voucher increased estimated course completion by more than offering the course increased voucher use (5.8 against 0.7 percentage points). Under the common sign in Assumption~\hyperref[Assumption:2.5]{2.5}, both estimates point to complements by Theorem~\hyperref[Theorem:3.1]{3.1}. Both 95 percent intervals include zero, so the sign remains uncertain.

Taking the two estimates at face value, Theorem~\hyperref[Theorem:3.2]{3.2} attributes about one sixth of joint use to complementarity (5.8 to 6.5 of 38.8 points, with a 95 percent interval of $-0.5$ to 17.9). Most women who use both would thus take up each treatment on its own, and most joint use would arise even if using one treatment did not change the value of the other. Allowing the sign to differ across women lowers the bottom of the estimated range below zero ($-11.0$ to 6.5 points, Proposition~\hyperref[Proposition:B.2]{B.2}).

Withdrawing the course would leave more women without any treatment than withdrawing the voucher (26.7 against 17.5 percent of all women, with both intervals excluding zero, Corollary~\hyperref[Corollary:3.4]{3.4}). Since the estimates point to complements, the use of the remaining treatment would also fall, by the changes in take-up reported above. Limiting each woman to one treatment would cost the program far fewer users. Under a common sign and Assumption~\hyperref[Assumption:3.3]{3.3}, at most 0.7 percent of all women would stop at the point estimates (with a 95 percent interval of 0.0 to 6.7 percent).

\begin{table}[htbp]
\centering
\renewcommand{\thetable}{4}
\caption[]{\textbf{Take-Up and Complementarity in Jordan.}}\label{tab:4}
\small\renewcommand{\arraystretch}{1.08}\setlength{\tabcolsep}{4pt}
\begin{tabular*}{\linewidth}{@{}l@{\extracolsep{\fill}}cc@{}}
\toprule
 & Estimate & 95 percent interval \\
\midrule
\multicolumn{3}{@{}l}{\emph{Take-up when one treatment is offered}} \\[1pt]
\hspace{1em}Voucher, $p_1^{\text{\normalfont solo}}$ & 49.8 & [44.5, 55.2] \\
\hspace{1em}Course, $p_2^{\text{\normalfont solo}}$ & 59.0 & [53.3, 64.3] \\
\addlinespace[5pt]
\multicolumn{3}{@{}l}{\emph{Choices when both are offered}} \\[1pt]
\hspace{1em}Neither, $p_0^{\text{\normalfont full}}$ & 23.5 & [18.8, 28.4] \\
\hspace{1em}Voucher only, $p_1^{\text{\normalfont full}}$ & 11.7 & [8.4, 15.4] \\
\hspace{1em}Course only, $p_2^{\text{\normalfont full}}$ & 26.1 & [21.4, 31.0] \\
\hspace{1em}Both, $p_b^{\text{\normalfont full}}$ & 38.8 & [33.8, 43.8] \\
\addlinespace[5pt]
\multicolumn{3}{@{}l}{\emph{Change in take-up when the other treatment is offered}} \\[1pt]
\hspace{1em}Voucher, $p_1^{\text{\normalfont shift}}$ & 0.7 & [$-6.7$, 8.2] \\
\hspace{1em}Course, $p_2^{\text{\normalfont shift}}$ & 5.8 & [$-1.6$, 12.9] \\
\addlinespace[5pt]
\multicolumn{3}{@{}l}{\emph{Joint take-up due to complementarity, $p_b^{\text{\normalfont full}}-p_b^{\text{\normalfont solo}}$}} \\[1pt]
\hspace{1em}Common sign & 5.8 to 6.5 & [$-0.5$, 17.9] \\
\hspace{1em}Sign may differ & $-11.0$ to 6.5 & [$-18.3$, 17.9] \\
\addlinespace[5pt]
\multicolumn{3}{@{}l}{\emph{Women who stop using any treatment}} \\[1pt]
\hspace{1em}Course withdrawn & 26.7 & [20.0, 33.8] \\
\hspace{1em}Voucher withdrawn & 17.5 & [10.8, 24.2] \\
\hspace{1em}One treatment per woman, common sign & 0.0 to 0.7 & [0.0, 6.7] \\
\bottomrule
\end{tabular*}
\par\vspace{4pt}\begin{minipage}{\linewidth}\setstretch{1}\footnotesize Note: Percent of all women. Changes and differences are in percentage points. A range gives the smallest and largest values consistent with the estimated take-up shares.\end{minipage}
\end{table}

\subsection{Treatment Effects}\label{sec:6.3}\checksec{6.3}{\thesubsection}

\begin{figure}[htbp]
\centering
\renewcommand{\thefigure}{16}
\includegraphics[width=\linewidth,height=.68\textheight,keepaspectratio]{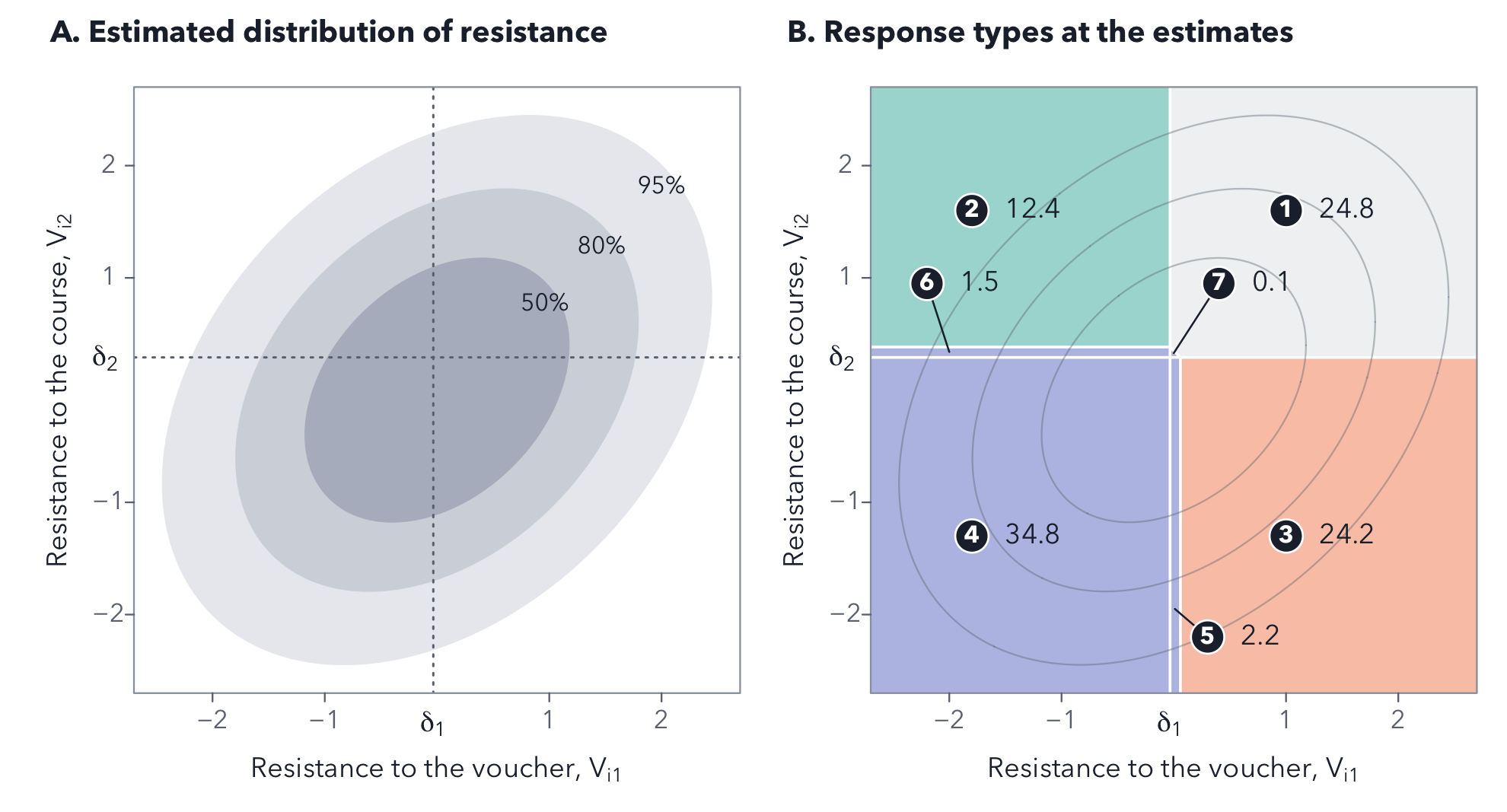}
\caption[]{\textbf{Estimated Choice Model in Jordan.} Note: The panels are those of Figure~\hyperref[fig:12]{12}, with the response types of Figure~\hyperref[fig:5]{5}. The number beside each type is its share in percent implied by the choice model and averaged over the covariates.}\label{fig:16}
\end{figure}

We estimate the same choice model as in India (Figure~\hyperref[fig:16]{16}). The estimated complementarity term is positive but small ($\kappa=0.09$, with a 95 percent interval of $-0.19$ to 0.36), and the estimated correlation between the two resistances is positive (0.34, with an interval of $-0.01$ to 0.69). Both intervals include zero. At these estimates, only about 4 percent of women would decline a treatment offered alone but use it when both are offered (types 5, 6, and 7). This agrees with the small role of complementarity in Section~\hyperref[sec:6.2]{6.2}.

The outcome is employment in January 2013, 17 months after the vouchers expired. We count a woman as employed if she did paid work in the past month or held a full-time or part-time job. Employment status is known for 1,235 of the 1,347 women, and 25.2 percent of the women offered nothing were employed. The estimated LATEs are nearly the same for both offers together and for the course alone (5.8 and 5.7 percentage points) and smaller for the voucher alone (3.2 points, Table~\hyperref[tab:C.4]{C.4}). All three intervals include zero, consistent with the finding of Groh et al.\ (\citeyear{groh2016}) that training had no detectable direct or interaction effect on employment. If women hired with a voucher displaced other participants, the no-interference condition in Assumption~\hyperref[Assumption:2.2]{2.2} would fail and the estimates could overstate the gains. 

\begin{figure}[htbp]
\centering
\renewcommand{\thefigure}{17}
\includegraphics[width=\linewidth,height=.68\textheight,keepaspectratio]{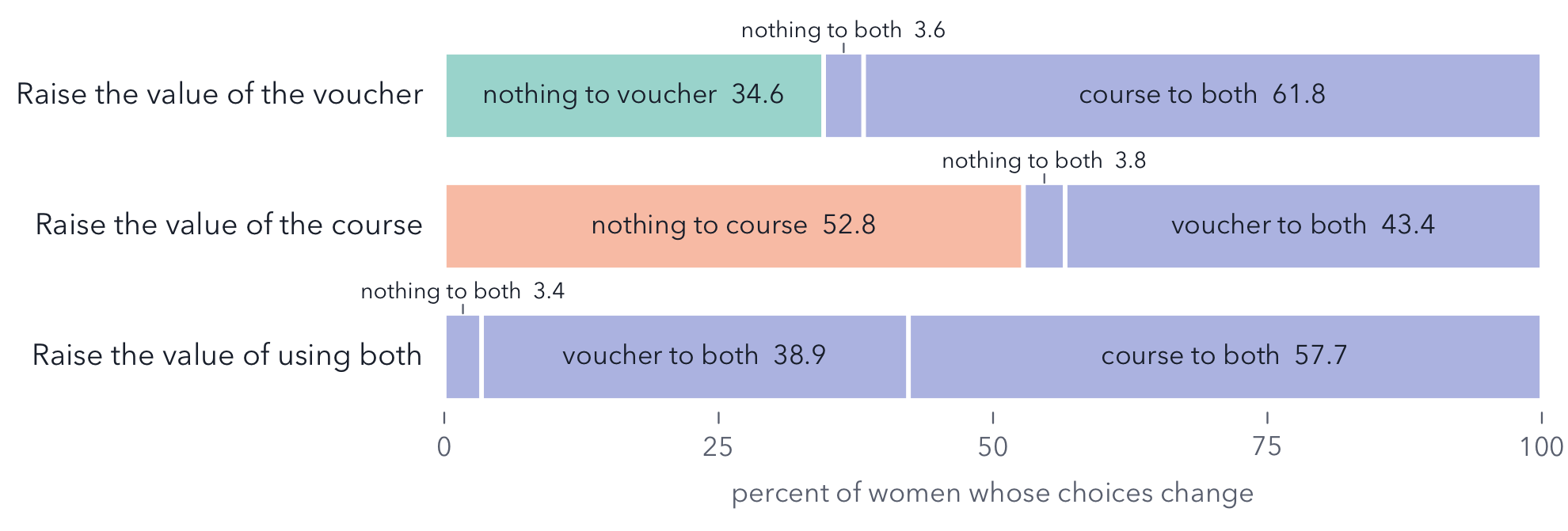}
\caption[]{\textbf{Participants at the Margin of Each Policy in Jordan.} Note: Composition of the women whose choices change after a small increase in $\delta_1$, $\delta_2$, or $\kappa$, in percent. Colors show the option that women move to.}\label{fig:17}
\end{figure}

The three subsidies of Section~\hyperref[sec:5.4]{5.4} differ in whom they reach (Figure~\hyperref[fig:17]{17} and Table~\hyperref[tab:C.5]{C.5}). A subsidy for the course mainly draws in women who use neither treatment. A subsidy for the voucher mainly leads women who already take the course to add the voucher. A subsidy for joint use almost always adds a second treatment to a first.

Their effects on employment are much less clear. Under common slopes the estimated MPRTE is positive for all three subsidies, and it is largest for the course (5.8 percentage points, against 4.4 for the voucher and 4.1 for joint use). None of these effects can be distinguished from zero, and neither can the differences between them. Under selection on gains the intervals are more than ten times as wide. The experiment thus gives no basis for choosing among the three subsidies by their effects on employment.

\section*{Declaration of generative AI and AI-assisted technologies in the manuscript preparation process}

During the preparation of this work, the author used Claude (Anthropic), Codex (OpenAI), and Gemini (Google) to draft and revise text, draft and check derivations and proofs, write and check code for the empirical applications, and prepare the figures. After using these tools, the author reviewed and edited the content as needed and takes full responsibility for the content.

\FloatBarrier
\clearpage
\begin{center}
{\Huge\bfseries Appendix\par}
\bigskip
{\Large\bfseries Complementarity in Program Take-Up: Marginal Treatment Effects in 2$\times$2 Factorial Experiments with Noncompliance\par}
\bigskip
Kentaro Kawato\par
Graduate School of Economics, The University of Tokyo\par
\end{center}
\startcontents[appendix]
\printcontents[appendix]{}{1}{\setcounter{tocdepth}{2}\section*{Contents}}
\clearpage\appendix\AppendixNumbering
\section{Proofs}\label{sec:A}\checksec{A}{\thesection}

The proofs in Appendices~\hyperref[sec:A.1]{A.1} through \hyperref[sec:A.5]{A.5} count participants by response type. A type is written as three consecutive symbols that give the choice from $\{0,1\}$, from $\{0,2\}$, and from the full menu, so $02b$ stands for $(0,2,b)$. The share of type $g$ is $\mathbb{P}(g)$, and $x^+=\max\{x,0\}$.

\subsection{Proof of Lemma 2.4}\label{sec:A.1}\checksec{A.1}{\thesubsection}

A single treatment chosen from the full menu must beat the outside option. Conversely, a participant who accepts either treatment on its own cannot choose the outside option from the full menu.

Write a type as three consecutive symbols in the order $\{0,\allowbreak 1\},\{0,\allowbreak 2\},\text{\normalfont full}$. Assumption~\hyperref[Assumption:2.3]{2.3} rules out zero utility for either single treatment. When both utilities are negative, only $0$ and $b$ can win. When exactly one is positive, only that treatment and $b$ can win. When both are positive, either single treatment or $b$ can win. These cases give the nine types in the lemma.

To see that each type occurs for some utilities, take the following triples $(u_i(1),u_i(2),\kappa_i)$. For fixed values $\delta_1$ and $\delta_2$, setting $V_{it}=\delta_t-u_i(t)$ implements the indicated utilities.
\begin{equation*}
\begin{array}{c|rrrrrrrrr}
 &000&101&022&12b&02b&10b&00b&121&122\\ \hline
u_i(1)&-1&1&-1&2&-1&1&-1&2&1\\
u_i(2)&-2&-1&1&1&1&-1&-2&1&2\\
\kappa_i&0&0&0&0&2&2&4&-3&-3
\end{array}
\end{equation*}

Adding the three entries in a column gives the utility of $b$. In every column the winner in each experimental menu is unique, and the two single treatments have distinct utilities. Mixing the columns therefore implements any distribution on the nine types.\hfill$\square$

\subsection{Proof of Lemma 2.6}\label{sec:A.2}\checksec{A.2}{\thesubsection}

The sign of $\kappa_i$ rules out some of the nine types. Counting the users of each option in each menu gives the shares of the others.

Suppose first that $\kappa_i\ge0$. If $u_i(1)>0$ and $u_i(2)>0$, then $u_i(b)=u_i(1)+u_i(2)+\kappa_i$ exceeds $u_i(1)$, $u_i(2)$, and $0$, and the participant chooses $b$ from the full menu. Types $121$ and $122$ therefore have zero share. Suppose next that $\kappa_i\le0$ and that the participant chooses $b$ from the full menu. Then $u_i(b)>u_i(2)$ gives $u_i(1)>-\kappa_i\ge0$, and $u_i(b)>u_i(1)$ gives $u_i(2)>-\kappa_i\ge0$. Types $02b$, $10b$, and $00b$ therefore have zero share.

By Assumptions~\hyperref[Assumption:2.1]{2.1} and \hyperref[Assumption:2.2]{2.2}, the four arms show the choices of the same population. Counting the types that choose each option from the full menu gives
\begin{equation*}
\begin{aligned}
p_0^{\text{\normalfont full}}&=\mathbb{P}(000),&
p_1^{\text{\normalfont full}}&=\mathbb{P}(101)+\mathbb{P}(121),\\
p_2^{\text{\normalfont full}}&=\mathbb{P}(022)+\mathbb{P}(122),&
p_b^{\text{\normalfont full}}&=\mathbb{P}(12b)+\mathbb{P}(02b)+\mathbb{P}(10b)+\mathbb{P}(00b).
\end{aligned}
\end{equation*}

Types $02b$ and $00b$ use treatment 1 when both treatments are offered and decline it when it is offered alone, and type $122$ does the reverse. For treatment 2 the corresponding types are $10b$, $00b$, and $121$. Hence
\begin{equation*}
\begin{aligned}
p_1^{\text{\normalfont shift}}&=\mathbb{P}(02b)+\mathbb{P}(00b)-\mathbb{P}(122),\\
p_2^{\text{\normalfont shift}}&=\mathbb{P}(10b)+\mathbb{P}(00b)-\mathbb{P}(121).
\end{aligned}
\end{equation*}

For part (i), set the shares of $02b$, $10b$, and $00b$ to zero and solve these equations. For part (ii), set the shares of $121$ and $122$ to zero, write $\mathbb{P}(00b)=p_b^{\text{\normalfont only}}$, and solve.\hfill$\square$

\subsection{Proof of Theorem 3.1}\label{sec:A.3}\checksec{A.3}{\thesubsection}

If $\kappa_i\ge0$ for all participants, types $121$ and $122$ have zero share by Lemma~\hyperref[Lemma:2.6]{2.6}, and equation~(\hyperref[eq:3]{3}) becomes
\begin{equation*}
p_1^{\text{\normalfont shift}}=\mathbb{P}(02b)+\mathbb{P}(00b)\ge0,\qquad
p_2^{\text{\normalfont shift}}=\mathbb{P}(10b)+\mathbb{P}(00b)\ge0 .
\end{equation*}

If $\kappa_i\le0$ for all participants, types $02b$, $10b$, and $00b$ have zero share, and
\begin{equation*}
p_1^{\text{\normalfont shift}}=-\mathbb{P}(122)\le0,\qquad
p_2^{\text{\normalfont shift}}=-\mathbb{P}(121)\le0 .
\end{equation*}

Under Assumption~\hyperref[Assumption:2.5]{2.5} a strictly positive shift excludes the nonpositive case, and a strictly negative shift excludes the nonnegative case.

If both shifts are zero, these equations leave only types $000$, $101$, $022$, and $12b$ under either sign. Each of the four types occurs for any given value of $\kappa_i$ when $|u_i(1)|$ and $|u_i(2)|$ are large enough. The observed take-up shares are therefore compatible with every value of $\kappa_i$.\hfill$\square$

\subsection{Proof of Theorem 3.2}\label{sec:A.4}\checksec{A.4}{\thesubsection}

Adding the two shifts counts type $00b$ twice. Correcting this count reduces the sharpness question to the feasible share of that type.

The participants who would take up each treatment on its own have types $12b$, $121$, and $122$. Those who choose $b$ from the full menu have types $12b$, $02b$, $10b$, and $00b$. Subtracting the two shares and using equation~(\hyperref[eq:3]{3}) gives
\begin{equation*}
\begin{aligned}
p_b^{\text{\normalfont full}}-p_b^{\text{\normalfont solo}}
&=\mathbb{P}(02b)+\mathbb{P}(10b)+\mathbb{P}(00b)-\mathbb{P}(121)-\mathbb{P}(122)\\
&=p_1^{\text{\normalfont shift}}+p_2^{\text{\normalfont shift}}-\mathbb{P}(00b) .
\end{aligned}
\end{equation*}

This is equation~(\hyperref[eq:4]{4}), and it holds whatever the signs of the $\kappa_i$.

(i) If $\kappa_i\le0$ for all participants, type $00b$ has zero share by Lemma~\hyperref[Lemma:2.6]{2.6}.

(ii) If $\kappa_i\ge0$ for all participants, Lemma~\hyperref[Lemma:2.6]{2.6} gives the shares of the four types that choose $b$,
\begin{equation*}
\begin{aligned}
\mathbb{P}(12b)&=p_b^{\text{\normalfont full}}-\sum_t p_t^{\text{\normalfont shift}}+p_b^{\text{\normalfont only}},\\
\mathbb{P}(02b)&=p_1^{\text{\normalfont shift}}-p_b^{\text{\normalfont only}},\qquad
\mathbb{P}(10b)=p_2^{\text{\normalfont shift}}-p_b^{\text{\normalfont only}},\\
\mathbb{P}(00b)&=p_b^{\text{\normalfont only}}.
\end{aligned}
\end{equation*}

These shares are nonnegative exactly when
\begin{equation*}
\max\Bigl\{0,\ \sum_t p_t^{\text{\normalfont shift}}-p_b^{\text{\normalfont full}}\Bigr\}
\le p_b^{\text{\normalfont only}}\le\min_t p_t^{\text{\normalfont shift}}.
\end{equation*}

They sum to $p_b^{\text{\normalfont full}}$ and reproduce both shifts, hence both solo shares. For every value of $p_b^{\text{\normalfont only}}$ in this interval, mix the first seven columns in the proof of Lemma~\hyperref[Lemma:2.4]{2.4} with these probabilities for $12b$, $02b$, $10b$, and $00b$ and with probabilities $p_0^{\text{\normalfont full}}$, $p_1^{\text{\normalfont full}}$, and $p_2^{\text{\normalfont full}}$ for $000$, $101$, and $022$, and assign the menu independently. All seven columns satisfy $\kappa_i\ge0$, and the interval for $p_b^{\text{\normalfont only}}$ is therefore sharp. By equation~(\hyperref[eq:4]{4}), $p_b^{\text{\normalfont full}}-p_b^{\text{\normalfont solo}}$ falls one for one with $p_b^{\text{\normalfont only}}$. Substituting the two endpoints gives $\max_t p_t^{\text{\normalfont shift}}$ and $\min\{\sum_t p_t^{\text{\normalfont shift}},p_b^{\text{\normalfont full}}\}$, and all values between them are attained.\hfill$\square$

\subsection{Proof of Corollary 3.4}\label{sec:A.5}\checksec{A.5}{\thesubsection}

Removing options can cause a participant to choose $0$ only if all remaining treatments have negative utility. The solo choices reveal which treatments meet this condition.

(i) Every participant who accepts $t$ on its own chooses something from the full menu. Subtracting the share $p_t^{\text{\normalfont solo}}$ of the former from the share $1-p_0^{\text{\normalfont full}}$ of the latter gives $1-p_0^{\text{\normalfont full}}-p_t^{\text{\normalfont solo}}$.

(ii) Under Assumption~\hyperref[Assumption:3.3]{3.3} a participant chooses $0$ from $\{0,1,2\}$ exactly when both solo choices are $0$. A tie between two positive single utilities has no bearing on this event. The types with this property are $000$ and $00b$, and only $00b$ uses anything from the full menu, so the share is $p_b^{\text{\normalfont only}}$. Theorem~\hyperref[Theorem:3.2]{3.2} gives $p_b^{\text{\normalfont only}}=0$ when $\kappa_i\le0$ and the interval for $p_b^{\text{\normalfont only}}$ when $\kappa_i\ge0$. The populations constructed in the proof of that theorem attain each value in the interval, and their choices from $\{0,1,2\}$ are unique as well.\hfill$\square$

\subsection{Proof of Theorem 4.6}\label{sec:A.6}\checksec{A.6}{\thesubsection}

By Assumptions~\hyperref[Assumption:2.2]{2.2} and \hyperref[Assumption:4.1]{4.1}, the potential outcomes and $V_i$ are independent of $M_i$ given $X_i$, and $T_i$ is a function of $(X_i,V_i,M_i)$. Assumption~\hyperref[Assumption:4.3]{4.3} then gives
\begin{equation*}
\begin{aligned}
\mathbb{E}[Y_i\mid X_i=x,M_i=M,T_i=s]
&=\mathbb{E}[\phi_X(x)'\beta_s+\gamma_s'\phi_V(V_i)\mid X_i=x,M_i=M,T_i=s]\\
&=\phi_X(x)'\beta_s+\gamma_s'\lambda_{M,s}(x).
\end{aligned}
\end{equation*}

By Assumption~\hyperref[Assumption:4.2]{4.2} the choice model is identified, and with it $\lambda_{M,s}(x)$, which is finite because $\phi_V(V_i)$ has a finite mean and every option in a menu is chosen with positive probability at every $x$. The choice probabilities are positive because the density of $V_i$ is positive everywhere. The left side is therefore observed for every $x$, $M$, and $s\in M$, and these equations are linear in the coefficients. When the regressors are not collinear under the restrictions of the specification, the solution is unique. Equation~(\hyperref[eq:6]{6}) gives the marginal treatment effects. The distribution of $(X_i,V_i)$ given $M_i$ and $T_i$ is known from the choice model and the distribution of $X_i$, and averaging over it gives the effects of Section~\hyperref[sec:4.1]{4.1}.\hfill$\square$

\subsection{Proof of Theorem 4.8}\label{sec:A.7}\checksec{A.7}{\thesubsection}

The regularity conditions of the theorem are as follows. The MTEs of the moves in Figure~\hyperref[fig:10]{10} are continuous in $v$, and near each boundary $f_V$ and its product with the absolute value of the MTE are bounded by integrable functions of the variable of integration.

We show that the numerator for $\delta_1$ in equation~(\hyperref[eq:10]{10}) is
\begin{equation*}
\begin{aligned}
&\mathbb{E}\Bigl[\int_{\delta_2+\max\{\kappa,0\}}^{\infty}\text{\normalfont MTE}_{0\to1}(X_i,(\delta_1,v_2))\,f_V(\delta_1,v_2;\psi)\,dv_2\\
&\quad+\int_{-\infty}^{\delta_2+\min\{\kappa,0\}}\text{\normalfont MTE}_{2\to b}(X_i,(\delta_1+\kappa,v_2))\,f_V(\delta_1+\kappa,v_2;\psi)\,dv_2\\
&\quad+\mathbf{1}\{\kappa>0\}\int_{\delta_2}^{\delta_2+\kappa}\text{\normalfont MTE}_{0\to b}(X_i,(\delta_1+\delta_2+\kappa-v_2,v_2))\,f_V(\delta_1+\delta_2+\kappa-v_2,v_2;\psi)\,dv_2\\
&\quad+\mathbf{1}\{\kappa<0\}\int_{\delta_2+\kappa}^{\delta_2}\text{\normalfont MTE}_{2\to1}(X_i,(\delta_1-\delta_2+v_2,v_2))\,f_V(\delta_1-\delta_2+v_2,v_2;\psi)\,dv_2\Bigr],
\end{aligned}\tag{A.1}\label{eq:A.1}
\end{equation*}
that the numerator for $\kappa$ is
\begin{equation*}
\begin{aligned}
&\mathbb{E}\Bigl[\int_{-\infty}^{\delta_1+\min\{\kappa,0\}}\text{\normalfont MTE}_{1\to b}(X_i,(v_1,\delta_2+\kappa))\,f_V(v_1,\delta_2+\kappa;\psi)\,dv_1\\
&\quad+\int_{-\infty}^{\delta_2+\min\{\kappa,0\}}\text{\normalfont MTE}_{2\to b}(X_i,(\delta_1+\kappa,v_2))\,f_V(\delta_1+\kappa,v_2;\psi)\,dv_2\\
&\quad+\mathbf{1}\{\kappa>0\}\int_{\delta_2}^{\delta_2+\kappa}\text{\normalfont MTE}_{0\to b}(X_i,(\delta_1+\delta_2+\kappa-v_2,v_2))\,f_V(\delta_1+\delta_2+\kappa-v_2,v_2;\psi)\,dv_2\Bigr],
\end{aligned}\tag{A.2}\label{eq:A.2}
\end{equation*}
and that each denominator is the numerator with every MTE replaced by one. Interchanging the two treatments gives the numerator for $\delta_2$. For $\kappa\ge0$, equation~(\hyperref[eq:A.2]{A.2}) is equation~(\hyperref[eq:11]{11}).

Under Assumption~\hyperref[Assumption:4.7]{4.7} the policy leaves potential outcomes unchanged, and both choices are functions of $(X_i,V_i)$ up to ties. Thus equation~(\hyperref[eq:5]{5}) gives
\begin{equation*}
\mathbb{E}[Y_i(T_i')-Y_i(T_i^0)\mid X_i,V_i]=\text{\normalfont MTE}_{T_i^0\to T_i'}(X_i,V_i).
\end{equation*}

Fix $x$ and raise one of the three parameters by $h>0$. Let $T_i^h$ denote the resulting choice. The increase raises the utilities of some options by $h$ and leaves the others unchanged, preserving the ranking within each group. Let $s'$ be the best option in the first group, $s$ the best in the second, and $z$ the utility of $s$ minus the utility of $s'$ before the policy. Apart from ties, a participant moves from $s$ to $s'$ when $0<z<h$.

Let $t$ be one treatment and $r$ the other. When $\delta_t$ rises, the first group is $\{t,b\}$ and the second is $\{0,r\}$. Option $t$ is better than $b$ if $v_r>\delta_r+\kappa$, and $0$ is better than $r$ if $v_r>\delta_r$. This gives the ranges in equation~(\hyperref[eq:A.1]{A.1}), and $z$ equals
\begin{equation*}
v_t-\delta_t,\qquad v_t-\delta_t-\kappa,\qquad v_t+v_r-\delta_t-\delta_r-\kappa,\qquad v_t-v_r-\delta_t+\delta_r
\end{equation*}
for the moves $0\to t$, $r\to b$, $0\to b$, and $r\to t$. The third has a nonempty range only if $\kappa>0$ and the fourth only if $\kappa<0$. The boundary is $z=0$, and at a given $v_r$ a utility difference of $z$ corresponds to the point that lies $z$ above the boundary in the $v_t$ coordinate. When $\kappa$ rises, the first group is $\{b\}$. For $r\to b$ the difference is $v_t-\delta_t-\kappa$, and $r$ is the best of $0$, $1$, and $2$ if $v_r<\delta_r+\min\{0,\kappa+z\}$. For $0\to b$ the difference is $v_1+v_2-\delta_1-\delta_2-\kappa$, and $0$ is the best if $\delta_2<v_2<\delta_2+\kappa+z$. As $z\downarrow0$ these ranges converge to those in equation~(\hyperref[eq:A.2]{A.2}). When $\kappa=0$, the range for $0\to b$ is $\delta_2<v_2<\delta_2+z$. Its length is $z$ and the integrand is bounded there, so this move contributes a term of order $h^2$, which vanishes after division by $h$.

Write $I(z)$ for the range of $v_r$ and $v(z,v_r)$ for the point at difference $z$. The change of variable from $v_t$ to $z$ has unit Jacobian. Since $V_i$ is independent of $X_i$, the change in the mean outcome divided by $h$ is
\begin{equation*}
\frac{\mathbb{E}[Y_i(T_i^h)]-\mathbb{E}[Y_i(T_i^0)]}{h}
=\sum_{s\to s'}\mathbb{E}\Bigl[\frac1h\int_0^{h}\int_{I(z)}\text{\normalfont MTE}_{s\to s'}(X_i,v(z,v_r))\,f_V(v(z,v_r);\psi)\,dv_r\,dz\Bigr].
\end{equation*}

Omitting the MTE gives $\mathbb{P}(T_i^h\ne T_i^0)/h$. This is the change in the share of participants who choose an option in the first group, divided by $h$, because every participant whose choice changes moves into that group. As $z\downarrow0$, the indicators of the integration ranges converge except at their endpoints. Continuity and the integrable bounds give convergence of each inner integral to its boundary value by dominated convergence. Its average over $0<z<h$ therefore converges to the same value. Since $X_i$ has finite support, the limit passes through the expectation. Each limiting denominator is positive because $f_V>0$ everywhere and each policy has a boundary of positive length. This proves equations~(\hyperref[eq:A.1]{A.1}) and (\hyperref[eq:A.2]{A.2}) and the corresponding expression for $\delta_2$, and taking ratios gives equation~(\hyperref[eq:10]{10}). Assumption~\hyperref[Assumption:4.2]{4.2} identifies the choice parameters and hence the boundaries and density. Theorem~\hyperref[Theorem:4.6]{4.6} identifies the MTEs under its conditions, which completes the proof.\hfill$\square$

\section{Additional Results}\label{sec:B}\checksec{B}{\thesection}

This appendix gives three results. The first two hold without the parametric model of Section~\hyperref[sec:4]{4}. Appendix~\hyperref[sec:B.1]{B.1} studies the average effect of offering another treatment. Appendix~\hyperref[sec:B.2]{B.2} studies what take-up reveals when the sign of complementarity may differ across participants. Appendix~\hyperref[sec:B.3]{B.3} shows that, under common slopes, the marginal treatment effects are identified without specifying the distribution of resistance.

\subsection{Effects of Offering Another Treatment}\label{sec:B.1}\checksec{B.1}{\thesubsection}

When one more treatment is offered, some participants change what they use. The menus before and after such an offer are both arms of the experiment, so the average effect on their outcomes follows from a comparison of two arms.

Let $T_i^0$ and $T_i'$ denote participant $i$'s choices from the original and expanded menus, respectively. We measure the effect of the expansion by the average change in outcomes among participants whose choices change,
\begin{equation*}
\mathbb{E}[Y_i(T_i')-Y_i(T_i^0)\mid T_i'\ne T_i^0].
\end{equation*}

This is a local average treatment effect (LATE) in the sense of Imbens and Angrist (\citeyear{imbens1994}). The instrument is the expansion of the menu, and the treatment is the use of an option that the expansion adds. Here the policy replaces one menu of the experiment by a larger one. Let $t$ be one treatment and $r$ the other. There are three kinds of such policies.

\begin{center}\small\setstretch{1.1}
\begin{tabular}{@{}>{\raggedright\arraybackslash}p{0.26\linewidth}>{\raggedright\arraybackslash}p{0.13\linewidth}>{\raggedright\arraybackslash}p{0.13\linewidth}>{\raggedright\arraybackslash}p{0.4\linewidth}@{}}
\toprule
Policy & Menu before & Menu after & Participants whose choices change \\
\midrule
Offer $t$ to people offered nothing & $\{0\}$ & $\{0,t\}$ & Those who use $t$ when it is offered alone, $T_i'=t$ \\
Offer $t$ to people offered $r$ & $\{0,r\}$ & $\text{\normalfont full}$ & Those who use $t$ when both are offered, $T_i'\in\{t,b\}$ \\
Offer both to people offered nothing & $\{0\}$ & $\text{\normalfont full}$ & Those who use something when both are offered, $T_i'\ne0$ \\
\bottomrule
\end{tabular}
\end{center}

For the first policy the participants whose choices change are those with $V_{it}<\delta_t$, and all of them move from nothing to treatment $t$. The effect of this policy is the LATE of treatment $t$, which Section~\hyperref[sec:4.1]{4.1} calls the single-treatment effect,
\begin{equation*}
\mathbb{E}[Y_i(t)-Y_i(0)\mid V_{it}<\delta_t].
\end{equation*}

\Needspace{5\baselineskip}
\renewcommand{\FixedNumber}{B.1}
\begin{fixedproposition}[Offering Another Treatment]\leavevmode\label{Proposition:B.1}\ignorespaces
Suppose Assumptions~\hyperref[Assumption:2.1]{2.1} through \hyperref[Assumption:2.3]{2.3} hold and the potential outcomes are integrable. Let $t$ be one treatment and $r$ the other.

(i) Let the menu change from $\{0\}$ to $\{0,t\}$. If $p_t^{\text{\normalfont solo}}>0$, the LATE is
\begin{equation*}
\mathbb{E}[Y_i(t)-Y_i(0)\mid V_{it}<\delta_t]
=\frac{\mathbb{E}[Y_i\mid M_i=\{0,t\}]-\mathbb{E}[Y_i\mid M_i=\{0\}]}{p_t^{\text{\normalfont solo}}}.
\end{equation*}

(ii) Let the menu change from $\{0,r\}$ to the full menu. If $p_t^{\text{\normalfont total}}>0$, the LATE is
\begin{equation*}
\mathbb{E}[Y_i(T_i')-Y_i(T_i^0)\mid T_i'\in\{t,b\}]
=\frac{\mathbb{E}[Y_i\mid M_i=\text{\normalfont full}]-\mathbb{E}[Y_i\mid M_i=\{0,r\}]}{p_t^{\text{\normalfont total}}}.
\end{equation*}

(iii) Let the menu change from $\{0\}$ to the full menu. If $p_0^{\text{\normalfont full}}<1$, the LATE is
\begin{equation*}
\mathbb{E}[Y_i(T_i')-Y_i(0)\mid T_i'\ne0]
=\frac{\mathbb{E}[Y_i\mid M_i=\text{\normalfont full}]-\mathbb{E}[Y_i\mid M_i=\{0\}]}{1-p_0^{\text{\normalfont full}}}.
\end{equation*}

\end{fixedproposition}

The options that were already in the menu keep their utilities, so a participant who chooses one of them after the change also chose it before. The difference in mean outcomes between the two arms is entirely due to the participants who choose a new option, and dividing it by their share gives their average effect. Both menus are arms of the experiment. The result therefore needs no common sign, no distribution of resistance, and no assumption about choices outside the experiment.

Except in part (i), the LATE is an average over several changes of choice. When treatment $t$ is offered to participants who are offered $r$, a participant can move from nothing to $t$, from $r$ to both, from nothing to both, or from $r$ to $t$. The third move occurs only if her complementarity term is positive and the fourth only if it is negative. When both treatments are offered to participants who are offered nothing, a participant can move to either treatment or to both. The comparison of two arms gives the average over these moves and does not separate them.

\medskip\noindent \textbf{Proof of Proposition~\hyperref[Proposition:B.1]{B.1}}\par\nobreak

When the original options keep their utilities, anyone who chooses an original option after the expansion must have chosen it before. The change in the population mean therefore comes entirely from those selecting a newly available option.

Let $M$ be the menu before the policy and $M'\supset M$ the menu after it, both arms of the experiment, so that $T_i^0$ and $T_i'$ are the choices of participant $i$ from $M$ and from $M'$. By Assumption~\hyperref[Assumption:2.2]{2.2} every option in $M$ has the same utility under both menus. If $T_i'\in M$, then $T_i'$ has the highest utility in $M'$ and therefore in $M$, and by Assumption~\hyperref[Assumption:2.3]{2.3} $T_i^0=T_i'$. If $T_i'\notin M$, then $T_i^0\ne T_i'$. The participants whose choices change are therefore those with $T_i'\notin M$, and $Y_i(T_i')=Y_i(T_i^0)$ for everyone else. Hence
\begin{equation*}
\mathbb{E}[Y_i(T_i')]-\mathbb{E}[Y_i(T_i^0)]
=\mathbb{E}[Y_i(T_i')-Y_i(T_i^0)\mid T_i'\notin M]\;\mathbb{P}(T_i'\notin M).
\end{equation*}

By Assumptions~\hyperref[Assumption:2.1]{2.1} and \hyperref[Assumption:2.2]{2.2}, $\mathbb{E}[Y_i(T_i')]=\mathbb{E}[Y_i\mid M_i=M']$, $\mathbb{E}[Y_i(T_i^0)]=\mathbb{E}[Y_i\mid M_i=M]$, and $\mathbb{P}(T_i'\notin M)=\mathbb{P}(T_i\notin M\mid M_i=M')$. When this probability is positive,
\begin{equation*}
\mathbb{E}[Y_i(T_i')-Y_i(T_i^0)\mid T_i'\ne T_i^0]
=\frac{\mathbb{E}[Y_i\mid M_i=M']-\mathbb{E}[Y_i\mid M_i=M]}{\mathbb{P}(T_i\notin M\mid M_i=M')}.
\end{equation*}

(i) For $M=\{0\}$ and $M'=\{0,t\}$ the new option is $t$. Apart from ties, it is chosen exactly when $u_i(t)>0$, that is, when $V_{it}<\delta_t$. Its share is $p_t^{\text{\normalfont solo}}$, and $T_i^0=0$ for every participant. (ii) For $M=\{0,r\}$ and $M'=\text{\normalfont full}$ the new options are $t$ and $b$. Their share is $p_t^{\text{\normalfont full}}+p_b^{\text{\normalfont full}}=p_t^{\text{\normalfont total}}$. (iii) For $M=\{0\}$ and $M'=\text{\normalfont full}$ the new options are $1$, $2$, and $b$. Their share is $1-p_0^{\text{\normalfont full}}$, and $T_i^0=0$ for every participant.\hfill$\square$

\subsection{Take-Up Without a Common Sign}\label{sec:B.2}\checksec{B.2}{\thesubsection}

Assumption~\hyperref[Assumption:2.5]{2.5} requires the two treatments to be complements for everyone or substitutes for everyone. This section drops it, so that some participants may find the two treatments complementary while others find them substitutes. All nine response types can then be present. The take-up shares still restrict the share of the only-both type and the difference between joint take-up and the share who would use each treatment on its own. Equation~(\hyperref[eq:4]{4}) does not use a common sign. Given the take-up shares, it lowers the difference by one point for each additional point in the share of the only-both type.

\Needspace{5\baselineskip}
\renewcommand{\FixedNumber}{B.2}
\begin{fixedproposition}[Sharp Ranges without a Common Sign]\leavevmode\label{Proposition:B.2}\ignorespaces
Under Assumptions~\hyperref[Assumption:2.1]{2.1} through \hyperref[Assumption:2.3]{2.3}, given compatible take-up shares, the sharp joint set for $p_b^{\text{\normalfont only}}$ and $p_b^{\text{\normalfont full}}-p_b^{\text{\normalfont solo}}$ consists of the pairs satisfying
\begin{equation*}
\begin{aligned}
L&\le p_b^{\text{\normalfont only}}\le U,\\
p_b^{\text{\normalfont full}}-p_b^{\text{\normalfont solo}}
&=\sum_t p_t^{\text{\normalfont shift}}-p_b^{\text{\normalfont only}},\\
L&=(1-p_1^{\text{\normalfont solo}}-p_2^{\text{\normalfont solo}}-p_0^{\text{\normalfont full}})^+,\\
U&=\min\{p_b^{\text{\normalfont full}},1-p_0^{\text{\normalfont full}}-p_1^{\text{\normalfont solo}},
1-p_0^{\text{\normalfont full}}-p_2^{\text{\normalfont solo}}\}.
\end{aligned}
\end{equation*}

In particular the second quantity ranges from $\sum_t p_t^{\text{\normalfont shift}}-U$ to $\min\{\sum_t p_t^{\text{\normalfont shift}},p_b^{\text{\normalfont full}}\}$, including both endpoints.

\end{fixedproposition}

\medskip\noindent \textbf{Proof of Proposition~\hyperref[Proposition:B.2]{B.2}}\par\nobreak

The identity in Theorem~\hyperref[Theorem:3.2]{3.2} holds for all nine types together. To attain a proposed share of $00b$, assign just enough mass to the two types switching to a single treatment to keep the shares of all types that use both nonnegative.

Let $f_1=\mathbb{P}(121)$ and $f_2=\mathbb{P}(122)$. The shift equations and full menu probabilities imply
\begin{equation*}
\begin{aligned}
\mathbb{P}(000)&=p_0^{\text{\normalfont full}},\\
\mathbb{P}(101)&=p_1^{\text{\normalfont full}}-f_1,&
\mathbb{P}(022)&=p_2^{\text{\normalfont full}}-f_2,\\
\mathbb{P}(10b)&=p_2^{\text{\normalfont shift}}+f_1-p_b^{\text{\normalfont only}},&
\mathbb{P}(02b)&=p_1^{\text{\normalfont shift}}+f_2-p_b^{\text{\normalfont only}},\\
\mathbb{P}(12b)&=p_b^{\text{\normalfont full}}-\sum_t p_t^{\text{\normalfont shift}}
-f_1-f_2+p_b^{\text{\normalfont only}} .
\end{aligned}
\end{equation*}

The last row and nonnegativity of $p_b^{\text{\normalfont only}}$ give $L$. Type $00b$ uses $b$ and rejects both solo offers, so its share cannot exceed $p_b^{\text{\normalfont full}}$ or either share $1-p_0^{\text{\normalfont full}}-p_t^{\text{\normalfont solo}}$. This gives $U$.

Conversely, take any $p_b^{\text{\normalfont only}}\in[L,U]$ and set $f_1=(p_b^{\text{\normalfont only}}-p_2^{\text{\normalfont shift}})^+$ and $f_2=(p_b^{\text{\normalfont only}}-p_1^{\text{\normalfont shift}})^+$. The upper restrictions give $f_t\le p_t^{\text{\normalfont full}}$, since $p_1^{\text{\normalfont full}}+p_2^{\text{\normalfont shift}}=1-p_0^{\text{\normalfont full}}-p_2^{\text{\normalfont solo}}$ and likewise with the indices reversed. The two positive parts make the third row nonnegative. If both $f_t$ are positive, the last row is $p_b^{\text{\normalfont full}}-p_b^{\text{\normalfont only}}\ge0$. If only $f_t$ is positive, it is $p_b^{\text{\normalfont full}}-p_t^{\text{\normalfont shift}}=p_t^{\text{\normalfont solo}}-p_t^{\text{\normalfont full}}\ge0$ by choice consistency. If neither is positive, the lower restriction gives nonnegativity. These probabilities sum to one and reproduce the observed take-up shares by construction. Mixing the nine utility columns in the proof of Lemma~\hyperref[Lemma:2.4]{2.4} and independently assigning menus completes the proof.\hfill$\square$

\subsection{Marginal Treatment Effects Under Common Slopes}\label{sec:B.3}\checksec{B.3}{\thesubsection}

Under common slopes the marginal treatment effects are identified without Assumption~\hyperref[Assumption:4.2]{4.2}, which specifies the distribution of resistance.

\Needspace{5\baselineskip}
\renewcommand{\FixedNumber}{B.3}
\begin{fixedproposition}[Common Slopes Without a Distribution of Resistance]\leavevmode\label{Proposition:B.3}\ignorespaces
Suppose Assumptions~\hyperref[Assumption:2.2]{2.2}, \hyperref[Assumption:4.1]{4.1}, \hyperref[Assumption:4.3]{4.3}, and \hyperref[Assumption:4.4]{4.4} hold and the potential outcomes are integrable. Then for every value $x$ of $X_i$, every $v$, and $t=1,2$,
\begin{equation*}
\begin{aligned}
\text{\normalfont MTE}_{0\to t}(x,v)&=\frac{\mathbb{E}[Y_i\mid X_i=x,M_i=\{0,t\}]-\mathbb{E}[Y_i\mid X_i=x,M_i=\{0\}]}{\mathbb{P}(T_i=t\mid X_i=x,M_i=\{0,t\})},\\[4pt]
\text{\normalfont MTE}_{0\to b}(x,v)&=\frac{\begin{gathered}\mathbb{E}[Y_i\mid X_i=x,M_i=\text{\normalfont full}]-\mathbb{E}[Y_i\mid X_i=x,M_i=\{0\}]\\[-8pt]
-\textstyle\sum_{t=1,2}\mathbb{P}(T_i=t\mid X_i=x,M_i=\text{\normalfont full})\,\text{\normalfont MTE}_{0\to t}(x,v)\end{gathered}}{\mathbb{P}(T_i=b\mid X_i=x,M_i=\text{\normalfont full})}.
\end{aligned}\tag{B.1}\label{eq:B.1}
\end{equation*}

The marginal treatment effects of the other moves are differences of these, and the effects of Section~\hyperref[sec:4.1]{4.1} are identified.

\end{fixedproposition}

The right sides contain only the mean outcomes and the take-up shares of the four arms. Under common slopes the marginal treatment effect does not vary with $v$. The change in the mean outcome caused by offering treatment $t$, divided by the share who take it up, is then the average effect of $t$ for everyone with covariates $x$, whatever their resistance. The full menu gives the effect of using both once the effects on the participants who use only one treatment are taken out. The proposition implies that, under common slopes, the identification of the effects of Section~\hyperref[sec:4.1]{4.1} does not rely on the shape of the distribution of resistance.

\medskip\noindent \textbf{Proof of Proposition~\hyperref[Proposition:B.3]{B.3}}\par\nobreak

By Assumptions~\hyperref[Assumption:2.2]{2.2} and \hyperref[Assumption:4.1]{4.1}, the potential outcomes and $V_i$ are independent of $M_i$ given $X_i$, and $T_i$ is a function of $(X_i,V_i,M_i)$. Assumptions~\hyperref[Assumption:4.3]{4.3} and \hyperref[Assumption:4.4]{4.4} give
\begin{equation*}
\text{\normalfont MTE}_{0\to s}(x,v)=\mathbb{E}[Y_i(s)-Y_i(0)\mid X_i=x,V_i=v]=\phi_X(x)'(\beta_s-\beta_0)
\end{equation*}
for every $v$. Conditioning on $V_i$ first, we obtain
\begin{equation*}
\begin{aligned}
&\mathbb{E}[Y_i\mid X_i=x,M_i=M]-\mathbb{E}[Y_i(0)\mid X_i=x]\\
&\quad=\sum_{s\in M,\,s\ne0}\mathbb{E}\bigl[\mathbf{1}\{T_i=s\}\{Y_i(s)-Y_i(0)\}\mid X_i=x,M_i=M\bigr]\\
&\quad=\sum_{s\in M,\,s\ne0}\mathbb{P}(T_i=s\mid X_i=x,M_i=M)\,\phi_X(x)'(\beta_s-\beta_0).
\end{aligned}
\end{equation*}

The menu $\{0\}$ gives $\mathbb{E}[Y_i(0)\mid X_i=x]=\mathbb{E}[Y_i\mid X_i=x,M_i=\{0\}]$. Substituting this into the equation for the menu $\{0,t\}$ and dividing by the take-up share gives the first line of equation~(\hyperref[eq:B.1]{B.1}). Substituting the result for $t=1,2$ into the equation for the full menu and solving for $\phi_X(x)'(\beta_b-\beta_0)$ gives the second. Each step divides by a take-up share that is positive because the density of $V_i$ is positive everywhere. By equation~(\hyperref[eq:5]{5}), $\text{\normalfont MTE}_{s\to s'}=\text{\normalfont MTE}_{0\to s'}-\text{\normalfont MTE}_{0\to s}$ for every other move. Because the marginal treatment effects do not depend on $v$, the effects of Section~\hyperref[sec:4.1]{4.1} are averages of them over the observed distribution of $X_i$ among the participants who make the stated choice.\hfill$\square$

\section{Additional Empirical Results}\label{sec:C}\checksec{C}{\thesection}

This appendix gives additional estimates for the two applications. Appendix~\hyperref[sec:C.1]{C.1} covers India, and Appendix~\hyperref[sec:C.2]{C.2} covers Jordan.

\subsection{India}\label{sec:C.1}\checksec{C.1}{\thesubsection}

Table~\hyperref[tab:C.1]{C.1} reports effects on participants who use both treatments under separate slopes. The estimated effects of using both rather than neither are similar to those in Table~\hyperref[tab:3]{3}, and their intervals exclude zero at 4, 8, and 16 months. The other estimates are unstable and their intervals are much wider, because the regressors in equation~(\hyperref[eq:7]{7}) are close to collinear for participants who use only one treatment. The MPRTEs under separate slopes have intervals that span hundreds or thousands of points, and we do not report them. Under common slopes we can also leave the distribution of resistance unspecified (Proposition~\hyperref[Proposition:B.3]{B.3}). The estimated effects of using both rather than neither are then similar or larger, but the wider intervals exclude zero only at 8 and 16 months.

\begin{table}[htbp]
\centering
\renewcommand{\thetable}{C.1}
\caption[]{\textbf{Effects on Participants Who Use Both Treatments in India Under Separate Slopes.}}\label{tab:C.1}
\small\renewcommand{\arraystretch}{1.08}\setlength{\tabcolsep}{3pt}
\begin{tabular*}{\linewidth}{@{}l@{\extracolsep{\fill}}cccc@{}}
\toprule
 & 4 months & 8 months & 16 months & 26 months \\
\midrule
\hspace{1em}Both rather than neither & $-2.83$ & $-3.54$ & $-3.13$ & $-1.86$ \\
 & [$-4.91$, $-0.65$] & [$-5.60$, $-1.77$] & [$-5.41$, $-0.76$] & [$-3.75$, 0.05] \\[2pt]
\hspace{1em}Adding livelihoods assistance to care & $-2.87$ & $-5.42$ & 2.74 & $-6.63$ \\
 & [$-19.29$, 14.24] & [$-21.67$, 12.03] & [$-11.43$, 15.72] & [$-22.17$, 12.07] \\[2pt]
\hspace{1em}Adding care to livelihoods assistance & $-3.05$ & 1.15 & $-3.14$ & $-4.38$ \\
 & [$-8.47$, 0.83] & [$-4.11$, 6.83] & [$-8.94$, 1.56] & [$-10.52$, 1.75] \\[2pt]
\hspace{1em}Interaction effect & $-3.10$ & $-0.73$ & 2.74 & $-9.15$ \\
 & [$-21.38$, 14.07] & [$-18.09$, 16.40] & [$-12.25$, 16.21] & [$-27.45$, 11.35] \\
\bottomrule
\end{tabular*}
\par\vspace{4pt}\begin{minipage}{\linewidth}\setstretch{1}\footnotesize Note: PHQ-9 points. Negative values are improvements, and columns give the time since recruitment. Brackets contain 95 percent intervals.\end{minipage}
\end{table}

Tables~\hyperref[tab:C.2]{C.2} and \hyperref[tab:C.3]{C.3} give the estimates behind Figures~\hyperref[fig:13]{13} and \hyperref[fig:14]{14} with their intervals.

\begin{table}[htbp]
\centering
\renewcommand{\thetable}{C.2}
\caption[]{\textbf{Participants at the Margin of Each Subsidy in India.}}\label{tab:C.2}
\small\renewcommand{\arraystretch}{1.08}\setlength{\tabcolsep}{4pt}
\begin{tabular*}{\linewidth}{@{}l@{\extracolsep{\fill}}ccc@{}}
\toprule
Change of choice & Psychiatric care ($\delta_1$) & Livelihoods assistance ($\delta_2$) & Joint use ($\kappa$) \\
\midrule
\hspace{1em}Neither to care & 31.1 & – & – \\
 & [22.4, 38.2] &  &  \\[2pt]
\hspace{1em}Neither to livelihoods assistance & – & 56.5 & – \\
 &  & [46.8, 62.0] &  \\[2pt]
\hspace{1em}Neither to both & 0.0 & 0.0 & 0.0 \\
 & [0.0, 3.5] & [0.0, 3.9] & [0.0, 3.3] \\[2pt]
\hspace{1em}Care to both & – & 32.0 & 34.8 \\
 &  & [19.9, 43.4] & [28.1, 40.8] \\[2pt]
\hspace{1em}Livelihoods assistance to both & 57.8 & – & 65.2 \\
 & [44.1, 67.2] &  & [58.7, 71.6] \\[2pt]
\hspace{1em}Livelihoods assistance to care & 11.1 & – & – \\
 & [0.0, 30.1] &  &  \\[2pt]
\hspace{1em}Care to livelihoods assistance & – & 11.5 & – \\
 &  & [0.0, 30.0] &  \\
\bottomrule
\end{tabular*}
\par\vspace{4pt}\begin{minipage}{\linewidth}\setstretch{1}\footnotesize Note: Percent of the participants whose choices change after a small increase in the parameter. Brackets contain 95 percent intervals. A dash marks a change that the policy cannot cause.\end{minipage}
\end{table}

\begin{table}[htbp]
\centering
\renewcommand{\thetable}{C.3}
\caption[]{\textbf{Marginal Policy-Relevant Treatment Effects in India.}}\label{tab:C.3}
\small\renewcommand{\arraystretch}{1.08}\setlength{\tabcolsep}{4pt}
\begin{tabular*}{\linewidth}{@{}l@{\extracolsep{\fill}}cccc@{}}
\toprule
Subsidy & 4 months & 8 months & 16 months & 26 months \\
\midrule
\multicolumn{5}{@{}l}{\emph{Common slopes}} \\[1pt]
\hspace{1em}Psychiatric care ($\delta_1$) & $-1.60$ & $-2.05$ & $-1.80$ & $-1.41$ \\
 & [$-3.14$, 0.02] & [$-3.76$, $-0.53$] & [$-3.54$, $-0.05$] & [$-3.04$, 0.14] \\[2pt]
\hspace{1em}Livelihoods assistance ($\delta_2$) & $-0.82$ & $-1.00$ & $-1.66$ & $-0.62$ \\
 & [$-1.90$, 0.39] & [$-2.22$, 0.11] & [$-2.84$, $-0.49$] & [$-1.68$, 0.53] \\[2pt]
\hspace{1em}Joint use ($\kappa$) & $-1.77$ & $-2.25$ & $-2.20$ & $-1.90$ \\
 & [$-3.44$, 0.004] & [$-3.90$, $-0.82$] & [$-4.27$, $-0.21$] & [$-3.52$, $-0.15$] \\[2pt]
\addlinespace[5pt]
\multicolumn{5}{@{}l}{\emph{Selection on gains}} \\[1pt]
\hspace{1em}Psychiatric care ($\delta_1$) & 0.30 & $-2.18$ & $-5.31$ & $-3.90$ \\
 & [$-4.41$, 8.28] & [$-8.07$, 4.49] & [$-12.65$, 0.69] & [$-12.44$, 2.31] \\[2pt]
\hspace{1em}Livelihoods assistance ($\delta_2$) & 1.29 & $-1.15$ & $-5.56$ & $-3.37$ \\
 & [$-3.57$, 10.58] & [$-7.99$, 6.15] & [$-13.53$, 1.34] & [$-12.37$, 3.18] \\[2pt]
\hspace{1em}Joint use ($\kappa$) & 0.95 & $-2.45$ & $-7.21$ & $-5.45$ \\
 & [$-5.71$, 10.17] & [$-9.85$, 6.15] & [$-16.40$, 1.40] & [$-14.69$, 3.16] \\
\bottomrule
\end{tabular*}
\par\vspace{4pt}\begin{minipage}{\linewidth}\setstretch{1}\footnotesize Note: PHQ-9 points, averaged over the participants at the margin of each subsidy. Negative values are improvements, and columns give the time since recruitment. Brackets contain 95 percent intervals.\end{minipage}
\end{table}

\subsection{Jordan}\label{sec:C.2}\checksec{C.2}{\thesubsection}

Table~\hyperref[tab:C.4]{C.4} gives the LATEs and the MPRTEs discussed in Section~\hyperref[sec:6.3]{6.3}, and Table~\hyperref[tab:C.5]{C.5} gives the estimates behind Figure~\hyperref[fig:17]{17}.

\begin{table}[htbp]
\centering
\renewcommand{\thetable}{C.4}
\caption[]{\textbf{Effects on Employment in Jordan.}}\label{tab:C.4}
\small\renewcommand{\arraystretch}{1.08}\setlength{\tabcolsep}{4pt}
\begin{tabular*}{\linewidth}{@{}l@{\extracolsep{\fill}}cc@{}}
\toprule
 & Estimate & 95 percent interval \\
\midrule
\multicolumn{3}{@{}l}{\emph{LATE}} \\[1pt]
\hspace{1em}Voucher offered alone & 3.2 & [$-8.1$, 15.7] \\
\hspace{1em}Course offered alone & 5.7 & [$-4.7$, 17.1] \\
\hspace{1em}Both offered & 5.8 & [$-3.3$, 14.2] \\
\addlinespace[5pt]
\multicolumn{3}{@{}l}{\emph{MPRTE, common slopes}} \\[1pt]
\hspace{1em}Voucher ($\delta_1$) & 4.4 & [$-5.9$, 15.4] \\
\hspace{1em}Course ($\delta_2$) & 5.8 & [$-3.0$, 14.0] \\
\hspace{1em}Joint use ($\kappa$) & 4.1 & [$-7.0$, 15.5] \\
\addlinespace[5pt]
\multicolumn{3}{@{}l}{\emph{MPRTE, selection on gains}} \\[1pt]
\hspace{1em}Voucher ($\delta_1$) & 14.6 & [$-136.6$, 136.4] \\
\hspace{1em}Course ($\delta_2$) & 17.1 & [$-156.2$, 149.0] \\
\hspace{1em}Joint use ($\kappa$) & 15.7 & [$-148.9$, 149.4] \\
\bottomrule
\end{tabular*}
\par\vspace{4pt}\begin{minipage}{\linewidth}\setstretch{1}\footnotesize Note: Percentage points. The outcome is employment in January 2013. Brackets contain 95 percent intervals.\end{minipage}
\end{table}

\begin{table}[htbp]
\centering
\renewcommand{\thetable}{C.5}
\caption[]{\textbf{Participants at the Margin of Each Subsidy in Jordan.}}\label{tab:C.5}
\small\renewcommand{\arraystretch}{1.08}\setlength{\tabcolsep}{4pt}
\begin{tabular*}{\linewidth}{@{}l@{\extracolsep{\fill}}ccc@{}}
\toprule
Change of choice & Voucher ($\delta_1$) & Course ($\delta_2$) & Joint use ($\kappa$) \\
\midrule
\hspace{1em}Neither to voucher & 34.6 & – & – \\
 & [27.6, 39.2] &  &  \\[2pt]
\hspace{1em}Neither to course & – & 52.8 & – \\
 &  & [42.4, 59.2] &  \\[2pt]
\hspace{1em}Neither to both & 3.6 & 3.8 & 3.4 \\
 & [0.0, 13.2] & [0.0, 13.9] & [0.0, 11.8] \\[2pt]
\hspace{1em}Voucher to both & – & 43.4 & 38.9 \\
 &  & [35.5, 47.9] & [33.4, 43.3] \\[2pt]
\hspace{1em}Course to both & 61.8 & – & 57.7 \\
 & [55.9, 65.9] &  & [51.3, 64.1] \\[2pt]
\hspace{1em}Course to voucher & 0.0 & – & – \\
 & [0.0, 8.3] &  &  \\[2pt]
\hspace{1em}Voucher to course & – & 0.0 & – \\
 &  & [0.0, 8.4] &  \\
\bottomrule
\end{tabular*}
\par\vspace{4pt}\begin{minipage}{\linewidth}\setstretch{1}\footnotesize Note: Percent of the women whose choices change after a small increase in the parameter. Brackets contain 95 percent intervals. A dash marks a change that the policy cannot cause.\end{minipage}
\end{table}

\stopcontents[appendix]
\end{document}